\RequirePackage{fix-cm}
\documentclass{IEEEoj}
\usepackage{cite}
\usepackage{amsmath,amssymb,amsfonts,mathtools,bm}
\usepackage{algorithmic}
\usepackage{graphicx,color}
\usepackage{textcomp}
\usepackage{booktabs}
\usepackage{array}
\usepackage{url}
\usepackage{multirow}
\usepackage[nolist,nohyperlinks]{acronym}

\usepackage[hidelinks]{hyperref}
\usepackage{svg}

\newcommand{\orcid}[1]{%
  \href{https://orcid.org/#1}{\includegraphics[width=10pt]{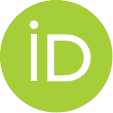}}%
}

\def\BibTeX{{\rm B\kern-.05em{\sc i\kern-.025em b}\kern-.08em
    T\kern-.1667em\lower.7ex\hbox{E}\kern-.125emX}}
\AtBeginDocument{\definecolor{ojcolor}{cmyk}{0.93,0.59,0.15,0.02}}
\def\OJlogo{\vspace{-4pt}\hskip-4pt\includegraphics[height=18pt]{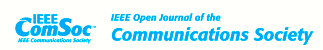}}

\newcommand{\I}{\mathbf I}
\newcommand{\C}{\mathbf C}
\newcommand{\E}{\mathbb E}

\newcommand{\tr}{\operatorname{tr}}

\newcommand{\Unif}{\mathcal U}

\newcommand{\cmark}{\checkmark}
\newcommand{\xmark}{--}
\newcommand{\pmark}{\(\circ\)}

\begin{document}
\receiveddate{XX Month, XXXX}
\reviseddate{XX Month, XXXX}
\accepteddate{XX Month, XXXX}
\publisheddate{XX Month, XXXX}
\currentdate{XX Month, XXXX}
\doiinfo{OJCOMS.XXXX.XXXXXXX}

\begin{acronym}
    \acro{ASE}{Amplified Spontaneous Emission}
    \acro{CDF}{Cumulative Distribution Function}
    \acro{DSP}{Digital Signal Processing}
    \acro{EDFA}{Erbium-Doped Fiber Amplifier}
    \acro{EGN}{Enhanced Gaussian Noise}
    \acro{GN}{Gaussian Noise}
    \acro{LMS}{Least Mean Squares}
    \acro{NLI}{Nonlinear Interference} 
    \acro{MIMO}{Multiple Input Multiple Output}
    \acro{MMSEE}{Minimum Mean Square Error Equalizer}
    \acro{ONDT}{Optical Network Digital Twin}
    \acro{PDF}{Probability Density Function}
    \acro{PDL}{Polarization-Dependent Loss}
    \acro{POOS}{Probability of Out of Service}
    \acro{QAM}{Quadrature Amplitude Modulation}
    \acro{QoT}{Quality of Transmission}
    \acro{RCM}{Reverse Channel Method}
    \acro{RMSE}{Root Mean Square Error}
    \acro{ROADM}{Reconfigurable Optical Add-Drop Multiplexer}
    \acro{ROP}{Received Optical Power}
    \acro{SDE}{Stochastic Differential Equation}
    \acro{SNR}{Signal-to-Noise Ratio}
    \acro{SSFM}{Split-Step Fourier Method}
    \acro{TRx}{Transceiver}
    \acro{WSS}{Wavelength Selective Switch}
    \acro{ZFE}{Zero Forcing Equalizer}
\end{acronym}

\title{Vector-Channel Modeling of PDL-Induced SNR in Coherent Optical Links: Exact Distributions and Moment Matching for MIMO Equalizers}

\author{ENRICO MIOTTO\IEEEauthorrefmark{1,2} \orcid{0009-0009-2112-6706} \IEEEmembership{(Graduate Student Member, IEEE)},\\ ANDREA D'AMICO\IEEEauthorrefmark{3} \orcid{0000-0003-0828-6157} \IEEEmembership{(Member, IEEE)}, TORU MANO\IEEEauthorrefmark{2} \orcid{0000-0001-8073-3623},\\ HIDEKI NISHIZAWA\IEEEauthorrefmark{2} \orcid{0000-0002-3241-7797} \IEEEmembership{(Senior Member, IEEE)},\\ YOSHIAKI SONE\IEEEauthorrefmark{2} \orcid{0000-0003-2839-311X} \IEEEmembership{(Senior Member, IEEE)}, AND VITTORIO CURRI\IEEEauthorrefmark{1} \orcid{0000-0003-0691-0067}
\IEEEmembership{(Fellow, IEEE)}}
\affil{Department of Electronics and Telecommunications, Politecnico di Torino, Turin, 10129, Italy}
\affil{NTT Network Innovation Laboratories, 1-1 Hikarinooka, Yokosuka, Kanagawa 239-0847, Japan}
\affil{NEC Laboratories America, 4 Independence Way, Princeton, New Jersey 08540, USA}
\corresp{CORRESPONDING AUTHOR: Enrico Miotto (e-mail: enrico.miotto@polito.it).}
\authornote{Politecnico di Torino has received funding from the European Union (EU) Horizon project "Smart European Networks for Sensing the Environment and Internet quality" (SENSEI) (GA: 101189545).\\EU-Japan Centre for Industrial Cooperation has received funding from the EU project "Eu-Japan Centre for Industrial Cooperation - Activities 2024-2026" (EUJCIC 2024-2026) (GA: 101189953)}
\markboth{Vector-Channel Modeling of PDL-Induced SNR in Coherent Optical Links: Exact Distributions and Moment Matching for MIMO Equalizers}{E. Miotto \textit{et al.}}

\begin{abstract}
Polarization-dependent loss (PDL) makes the post-equalization signal-to-noise ratio (SNR) of dual-polarization coherent links random, complicating outage-based margin assessment. Scalar receiver models can overlook polarization mixing and consequently predict optimistic margins. We derive PDL-induced SNR distributions for links with cascaded PDL elements, distributed amplifier noise, and transceiver noise under negligible bandwidth limitations, assuming Multiple Input Multiple Output (MIMO) equalization at the receiver side. For MIMO zero-forcing equalization, we show that the inverse-channel factor at each PDL element follows a uniform law. This yields an exact recursive density for characterized per-device PDL and efficient moment-matched approximations for characterized and statistical device magnitudes. For ideal MIMO minimum mean square error equalization, we propagate the trace and determinant of the input-referred noise covariance to obtain the exact marginal SNR distribution. We validate the models against time-domain simulations employing a joint two-polarization adaptive Least Mean Squares equalizer. Scalar zero forcing agrees with the simulations at low PDL but overestimates the 1\% SNR quantile by 2.42 dB in a high PDL stress test and remains optimistic for nonuniform PDL. The MIMO models reproduce the simulated distributions more closely, while MIMO zero forcing and minimum mean square error give similar predictions in the scenarios considered. Moment-matching offers an efficient, disaggregable approach to statistical margin assessment in Optical Network Digital Twins.
\end{abstract}
\begin{IEEEkeywords}
Coherent optical communications, MIMO Equalization, Optical Network Digital Twin, Polarization-Dependent Loss, Statistical Margin Assessment.
\end{IEEEkeywords}
\maketitle

\section{INTRODUCTION}
\label{sec:intro}

\begin{figure*}[ht]
    \centering
    \includegraphics[width=0.85\textwidth]{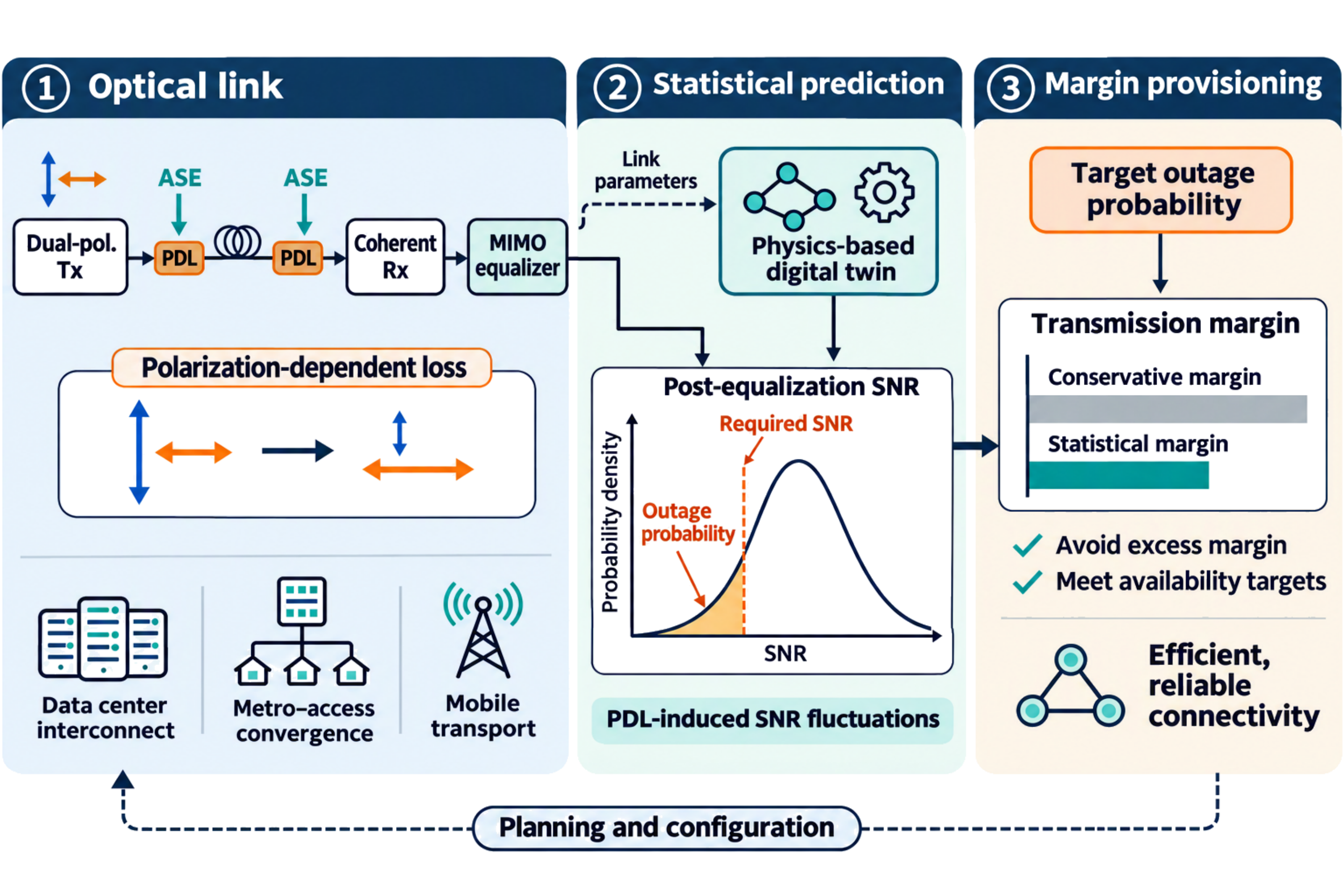}
    \caption{A physics-based digital twin predicts the distribution of post-equalization SNR in a dual-polarization coherent link subject to PDL. The shaded lower tail represents the probability that the SNR falls below the required threshold. This estimate informs transmission margin selection for a target outage probability.}
    \label{fig:pdl_ondt}
\end{figure*}

Accurate estimation of transmission margins is central to scaling connectivity in next-generation optical networks while maintaining service availability for demanding applications such as data center interconnects, 5G mobile transport, and edge computing. Recent research highlighted the importance of reducing margins, while keeping the reliability required by massive data exchange~\cite{Pointurier2017Design,Filer2019Low,Boertjes2019Practical}.

In this context, \acp{ONDT} can support tighter margin provisioning by predicting both nominal link \ac{QoT} and the risk of falling below the required \ac{SNR}.
At the physical layer, route-specific \ac{QoT} estimates can be
obtained by combining models of the impairments introduced by the
network elements traversed by each lightpath~\cite{Ferrari2020GNPy,Curri2022GNPy}.
For operational use, these models must remain aligned with the network
state and provide the fidelity required by the intended decision~\cite{nishizawa2026opticalnetworkdigitaltwin}.
Statistical margin provisioning therefore also requires modeling
impairments that cause fluctuations around the nominal \ac{SNR}.

\ac{PDL} is a major source of \ac{SNR} fluctuations in dual-polarization coherent links, especially when a lightpath crosses multiple network nodes, where \acp{ROADM} equipped with \ac{WSS} perform optical switching.
\ac{PDL} causes unbalanced loss among the two main polarization tributaries of the optical signal. \ac{PDL} is related to \ac{SNR} fluctuation because it is a time-varying random process governed by two sources of randomness. First, fiber birefringence is responsible for random polarization rotations depending on mechanical stress, vibrations and temperature variations~\cite{Nelson2011Statistics}. Consequently, the state of polarization of a signal right before crossing a \ac{PDL} device is generally unknown and modeled as a random isotropic rotation on the Poincar\'e sphere. Moreover, \ac{PDL} is commonly defined in terms of the ratio between the maximum and minimum loss experienced by the optical signal crossing a \ac{PDL} device, for all the possible input states of polarization. Unfortunately, the per-device \ac{PDL} magnitude is port and frequency dependent~\cite{Borraccini2023WSSPDL}, which adds a possible second level of randomness, if no experimental characterization or \ac{PDL} monitoring are available.

Reliable margin assessment for \ac{PDL}-impaired optical links therefore requires statistical models that capture its impact on the lower tail of the post-equalization \ac{SNR} distribution. The approach we follow in this work is depicted in \autoref{fig:pdl_ondt}, which shows how an \ac{ONDT} can operate to provide reduced and effective outage-based margins given the knowledge of the statistics of the \ac{SNR}. Past work, motivated by developing such a framework, focused on computing the \ac{PDL}-induced \ac{SNR} \ac{PDF} for per-device characterized \ac{PDL} magnitude with exact formulas~\cite{Miotto2026Exact}, and for per-device statistical \ac{PDL} magnitude with moment-matching approximations~\cite{Miotto2026Disaggregable}. In both cases, a simplified scalar \ac{ZFE} was assumed in the channel model, giving a statistical \ac{SNR} expression dependent on random attenuations. As will be detailed in the following, this hypothesis is reasonable only when the per-device \ac{PDL} magnitude is limited because a dual-polarization optical link is actually a 2x2 \ac{MIMO} system~\cite{Savory2010Digital,Fludger2008}. Therefore, the statistical \ac{SNR} expression derived from the channel model should account for a vectorial channel with random Jones matrices, rather than single-polarization scalar random attenuations.
We will show that neglecting cross-polarization mixing can be nonconservative. In addition to the simple \ac{ZFE}, we include in the framework the \ac{MIMO} \ac{MMSEE} for the case of per-device characterized \ac{PDL}.

In this work, the contribution is therefore fourfold:
\begin{itemize}
    \item We derive the per-device inverse-channel factor for the  \ac{MIMO} \ac{ZFE} and establish its relationship with the scalar model.
    \item Using this factor, we obtain an exact recursive \ac{SNR}
    density for characterized per-device \ac{PDL} and moment-matched
    approximations for both characterized and statistical magnitudes.
    \item For characterized per-device \ac{PDL}, we derive the exact \ac{SNR} distribution of \ac{MIMO} \ac{MMSEE} by propagating the trace and determinant of the noise covariance.
    \item We validate the models against time-domain simulations with joint two-polarization adaptive \ac{LMS} equalization.
\end{itemize}

All these models are based on the hinge model for \ac{PDL}~\cite{Nelson2011Statistics,Zarkosvky2020Statistical}, which considers the \ac{PDL} as concentrated in precisely located points along the optical link, represented by \ac{PDL} devices. This approach is particularly suitable for Metro networks, where \ac{PDL} is mainly introduced at the network node level, but it has also been shown to be effective in long-haul links~\cite{Nelson2011Statistics}.

Regarding validation, the adoption of time-domain simulations, replicating the physical system, allows us to compare the prediction of the model with an independent propagation scenario. The strength of our statistical models is that they do not require sampling Jones matrices to assess the \ac{PDL} penalty, which is ideal for \ac{ONDT} scopes. However, the time-domain simulator propagates a modulated signal, implements the \ac{PDL} effect through Jones matrix sampling, and adopts a realistic adaptive equalization scheme to restore the received signal. Thus, model validation is independent of modeling choices and assumptions and proves to be more rigorous and reliable.
The drawback of time-domain simulations is that they are time-consuming and computationally demanding, therefore limiting the number of samples that can be simulated.

In this work, we focus on scenarios where \ac{PDL} is significant with respect to other impairments, such as Metro networks. In Metro networks, characterized by several \acp{ROADM}, low transmitted power, and short links, the \ac{NLI} is limited~\cite{Agrell2024Roadmap}, and therefore we exclude \ac{NLI} in our channel model, focusing on links mainly impaired by \ac{ASE} noise due to optical amplification. As proposed in \cite{Rosso2025Is}, \ac{NLI} can conservatively be considered as a Gaussian noise source at the end of the lightpath, but further works will focus on including it in our statistical framework. Moreover, we assume polarization mode dispersion and chromatic dispersion to be fully compensated in the receiver \ac{DSP} since our target is to isolate the \ac{PDL} penalty. Finally, we suppose a negligible bandwidth limitation, since exploring the implication of filtering in \ac{PDL}-impaired optical links is left for further studies. Consequently, our \ac{MIMO} equalization models do not include taps dependency, and the receiver algorithm implemented in our time-domain simulator exploits a large number of taps to keep the focus on the \ac{PDL} penalty without any taps-dependent impairment. Other than negligible filtering, the assumption of no bandwidth limitation is reasonable since for a \ac{WSS} the \ac{PDL} magnitude depends on the frequency-port combinations, but the corresponding loss is modeled as flat on the channel under test.

After providing in this section a brief review of works related to \ac{PDL}-induced \ac{SNR} modeling and outage evaluation, in Section~\ref{sec:modeling} we derive all the \ac{MIMO}-based analytical models, discussing the corresponding hypothesis and limitations. Finally, in Section~\ref{sec:validation}, we describe the simulation setup and compare the developed models with the outcome of time-domain simulations.

\begin{table*}[ht]
    \caption{Main contributions about PDL-induced SNR distribution modeling and Statistical Margin Assessment. \cmark: included; \pmark: partially included or subject to restrictive assumptions; \xmark: not addressed. MF = Matched Filter; CLT = Central Limit Theorem.}
    \label{tab:review}
    \centering
    {\scriptsize
    \begin{tabular}{|c|c|c|c|c|c|c|c|c|c|c|c|}
        \hline
        \multirow{2}{*}{Work} & \multirow{2}{*}{Year} & \multirow{2}{*}{\shortstack{\rule{0pt}{3ex}Equalization\\Model}} & \multirow{2}{*}{\shortstack{\rule{0pt}{3ex}TRx\\noise}} & \multicolumn{6}{c|}{Modeling} & \multirow{2}{*}{NLI} & \multirow{2}{*}{Validation} \\
        \cline{5-10}
        & & & & \shortstack{SNR \ac{PDF}\\ model} & \shortstack{\ac{SNR} \ac{PDF}\\comput.} & \shortstack{\rule{0pt}{3ex}No $J_i$\\sampling} & Disaggr. & \shortstack{Comput.\\Efficiency} & \shortstack{per-dev.\\PDL} & & \\
         \hline
         \hline
        \shortstack{Shtaif \\ \cite{Shtaif2008Performance}} & 2008 & \shortstack{Ideal\\MF} & \xmark & \shortstack{\rule{0pt}{3ex}Gaussian\\1st ord. pert.} & Analytical & \cmark & \cmark & \shortstack{High} & Low & \xmark & \shortstack{Model-based\\Monte Carlo}\\
         \hline
         \shortstack{Dou et al. \\ \cite{Dou2011Analysis}} & 2011 & \shortstack{MIMO\\ZFE} & \xmark & \shortstack{\rule{0pt}{3ex}Gaussian\\SDE pert.} & Analytical & \cmark & \cmark & \shortstack{High} & Low & \xmark & \shortstack{RCM\\ Monte Carlo}\\
         \hline
         \shortstack{Serena et al.\\ \cite{Serena2018Gaussian}} & 2018 & \shortstack{Ideal\\MF} & \xmark & \shortstack{GN\\Model} & \shortstack{Monte\\Carlo} & \xmark & \xmark & Medium & \shortstack{Arbitrary\\Deterministic} & \cmark & \shortstack{\rule{0pt}{3ex}Experiments,\\ SSFM\\Monte Carlo} \\
         \hline
         \shortstack{\rule{0pt}{3ex}Serena et al.\\ \cite{Serena2020Enhanced}} & 2020 & \shortstack{MIMO\\ZFE} & \xmark & \shortstack{EGN\\Model} & \shortstack{Monte\\Carlo} & \xmark & \xmark & Medium & \shortstack{Arbitrary\\Deterministic} & \cmark & \shortstack{SSFM\\Monte Carlo}\\
         \hline
         \shortstack{\rule{0pt}{3ex}Cartledge et al.\\ \cite{Cartledge2021Estimating}} & 2021 & \shortstack{Ideal\\Pol. demux} & \xmark & \shortstack{Threshold\\Exceedance} & \shortstack{System\\simul.} & \xmark & \xmark & Low & \shortstack{Arbitrary\\Deterministic} & \xmark & \shortstack{Time-Domain\\Monte Carlo} \\
         \hline
         \shortstack{\rule{0pt}{3ex}Cartledge et al.\\ \cite{Cartledge2021Impact}} & 2021 & \shortstack{Ideal\\Pol. demux} & \cmark & \shortstack{Threshold\\Exceedance} & \shortstack{System\\simul.} & \xmark & \xmark & Low & \shortstack{Arbitrary\\Deterministic} & \xmark & \shortstack{Time-Domain\\Monte Carlo} \\
         \hline
         \shortstack{\rule{0pt}{3ex}Cartledge et al.\\ \cite{Cartledge2022Outage}} & 2022 & \shortstack{Ideal\\Pol. demux} & \cmark & \shortstack{Threshold\\Exceedance} & \shortstack{System\\simul.} & \xmark & \xmark & Low & \shortstack{Arbitrary\\Deterministic} & \cmark & \shortstack{Time-Domain\\Monte Carlo} \\
         \hline
         \shortstack{\rule{0pt}{3ex}D'Amico et al.\\ \cite{DAmico2023Disaggregated}} & 2023 & \shortstack{Ideal\\MF} & \xmark & \shortstack{Gaussian\\Cov. Prop.} & Analytical & \cmark & \cmark & \shortstack{High} & Low & \xmark & \shortstack{Model-based\\Monte Carlo} \\
         \hline
         \shortstack{\rule{0pt}{3ex}Miotto et al.\\ \cite{Miotto2026Exact}} & 2026 & \shortstack{Scalar\\ZFE} & \xmark & \shortstack{Exact\\PDF} & Analytical & \cmark & \pmark & Medium & \shortstack{Arbitrary\\Deterministic} & \xmark & \shortstack{Model-based\\Monte Carlo} \\
         \hline
         \shortstack{\rule{0pt}{3ex}Miotto et al.\\ \cite{Miotto2026Disaggregable}} & 2026 & \shortstack{Scalar\\ZFE} & \cmark & \shortstack{Moment\\Matching} & Analytical & \cmark & \cmark & \shortstack{High} & \shortstack{Statistical} & \xmark & \shortstack{Model-based\\Monte Carlo} \\
         \hline
         \shortstack{\rule{0pt}{3ex}Miotto et al.\\ (Preprint)\\ \cite{Miotto2026Analytical}} & \shortstack{2026} & \shortstack{Scalar\\ZFE} & \cmark & \shortstack{Gaussian CLT,\\Moment\\Matching} & Analytical & \cmark & \cmark & \shortstack{High} & \shortstack{Arbitrary\\Deterministic} & \xmark & \shortstack{Experiments,\\Model-based\\Monte Carlo}\\
         \hline
         \textbf{This Work} & \xmark & \shortstack{MIMO\\ZFE,\\MIMO\\MMSEE} & \cmark & \shortstack{\rule{0pt}{3ex}Exact\\PDF, 
         \\Moment\\Matching} & Analytical & \cmark & \shortstack{\pmark \\ \\ \cmark} & \shortstack{Medium,\\ \\High} & \shortstack{Arbitrary\\Deterministic,\\Statistical} & \xmark & \shortstack{Time-Domain\\Monte Carlo} \\
         \hline
         
    \end{tabular}}
\end{table*}

\subsection{Review on PDL-induced Statistical Margin Assessment}
\label{sec:review}

Since the advent of coherent dual-polarization systems, the challenge of determining the \ac{QoT} for systems affected by \ac{PDL} has arisen. In \autoref{tab:review}, we report the main contributions, which focused on modeling the \ac{PDL}-induced \ac{SNR} statistics for performing outage-based margin assessment. The common feature of the listed works is that the procedure followed to obtain the \ac{PDL} margin implies determining the \ac{SNR} \ac{PDF}, which is then integrated according to the target \ac{POOS}. Nevertheless, the considered contributions differ in several aspects. The approaches differ in how the \ac{SNR} distribution is modeled and computed; how the models are validated; and on the modeling assumptions. 
Early works from 2008 to 2011 proposed computationally light analytical models based on Gaussian approximations~\cite{Shtaif2008Performance,Dou2011Analysis}. In particular, \cite{Shtaif2008Performance} poses the basis of \ac{PDL}-induced \ac{SNR} statistical modeling by deriving the coherency matrix of the noise and applying a first-order perturbation to analyze the distance of received constellation points assuming an ideal receiver. In \cite{Dou2011Analysis}, the authors start from the \ac{RCM}~\cite{Tao2009Fast}, and develop a Gaussian approximation of the post-equalization \ac{SNR} based on \ac{SDE} and Ito calculus, notably including \ac{MIMO} \ac{ZFE} in their channel model. The main limitation of \cite{Shtaif2008Performance} and \cite{Dou2011Analysis} is that they assume a large number of \ac{PDL} devices, requiring a sufficiently low per-device \ac{PDL} magnitude. These constraints are reasonable when considering amplified links with many \acp{EDFA} as the main items introducing \ac{PDL}, but are less applicable in Metro networks, in which a significant amount of \ac{PDL} is concentrated at the network node level due to optical switching performed by \ac{ROADM}.
After these preliminary attempts, from 2011 to 2022, modeling effort has focused on improving the accuracy of margin assessment, trying to include in the \ac{PDL} analysis other impairments, such as \ac{NLI} and \ac{TRx} noise. However, the computational efficiency has been reduced compared with the first simple analytical models. Moreover, to obtain the \ac{PDL}-induced \ac{SNR} \ac{PDF}, it is required to sample random realizations of the per-element Jones matrix; therefore such models should not be considered fully analytical.
Considering the research groups that worked on the 2011-2022 period, two subsequent main lines of research can be identified. After preliminary simulation observations~\cite{Rossi2014Polarization}, earlier works from the University of Parma~\cite{Serena2018Gaussian,Serena2020Enhanced} focused on the interaction between \ac{PDL} and \ac{NLI}. They extended the \ac{GN} and \ac{EGN} models to account for \ac{PDL}, and they sampled random realizations of the Jones matrix in each \ac{PDL} element to build an empirical Monte Carlo \ac{SNR} distribution, from which the margin is computed through tail integration. Validations were performed through experiments~\cite{Serena2018Gaussian} and Monte Carlo iteration of \ac{SSFM} to account for \ac{NLI}~\cite{Serena2020Enhanced}.
The second group that contributed to the margin assessment for \ac{PDL}-impaired optical links was Queen's University, starting with fitting the \ac{SNR} distribution on link realizations~\cite{Cartledge2020Estimating}. Their proposed model, which was the core of the contributions included in \autoref{tab:review}, is based on the Threshold Exceedance theory~\cite{Cartledge2021Estimating}. The advantage of Threshold Exceedance is that you do not need any assumption on the shape of the \ac{PDL}-induced \ac{SNR} distribution, conversely, as is done for Gaussian approximations and moment-matching, and you can avoid sampling extremely improbable link realizations, exploiting the knowledge of the distributions up to a certain threshold. However, the model needs samples of the physical system to estimate the parameters of the distribution, resulting in a high computational cost, involving extracting Jones matrices realizations. This approach was shown to be accurate and was adapted to include \ac{TRx} noise~\cite{Cartledge2021Impact} and \ac{NLI}~\cite{Cartledge2022Outage}.

In 2023, the intention to include the \ac{PDL} penalty in the transmission model of an \ac{ONDT} led the pursuit of the adoption of disaggregated models, renewing the interest in Gaussian-based, efficient, and analytical approximations~\cite{DAmico2023Disaggregated}. Focusing on \ac{ONDT} needs, from 2026, the Polytechnic University of Turin began to pursue disaggregation within analytical models, for which the sampling of Jones matrices is not required. The first step was the derivation of an exact analytical formula for the \ac{PDL}-induced \ac{SNR} distribution~\cite{Miotto2026Exact}. The limitation of this approach is that the exact analytical formula requires the evaluation of multiple nested integrals, which is less computationally efficient than Gaussian-based approximations. However, despite further attempts to exploit Gaussian approximations, which were shown to be promising when the per-device \ac{PDL} magnitude is limited~\cite{Miotto2026Closed}, further work showed that the convergence of Gaussian approximations in the case of arbitrary \ac{PDL} is not guaranteed; therefore such models can be nonconservative for some links with challenging \ac{PDL} configurations~\cite{Miotto2026Analytical}. The computational efficiency and Gaussian convergence issues, together with the difficulty in characterizing the per-device \ac{PDL} magnitude for all the possible frequency-port combinations, lead to considering moment-matching theory as \ac{SNR} distribution model~\cite{Miotto2026Disaggregable}. The idea is to compute the statistical moments of the \ac{SNR} and match them to a known family of functions (such as log-skew-normal). Therefore, compared to the exact \ac{PDF} formula, there is a need to choose a distribution family, and the corresponding rigorous assessment of an accuracy bound is still an open research problem. As can be noticed in \autoref{tab:review}, one of the main limitations of the most recent research line from the Polytechnic University of Turin is the equalization modeling hypothesis. Scalar \ac{ZFE}, operating independently on the two polarization axes, is a good approximation when the per-device \ac{PDL} is relatively small. However, as will be discussed in this work, when the per-device \ac{PDL} magnitude is high, cross-polarization mixing is not accounted for in the scalar Equalizer assumption. Therefore, it is pivotal to update the models of \cite{Miotto2026Exact,Miotto2026Disaggregable,Miotto2026Analytical} considering \ac{MIMO} equalization while keeping the approach suited for \ac{ONDT} applications. From the validation point of view, this work compares the models with time-domain simulations, which provides a reliable and independent reference, reproducing the propagation of the signal in a simulator of the physical dual-polarization system, and implementing adaptive equalization of the received signal. In particular, the time-domain simulator is independent of the analytical \ac{PDF} computation and ideal equalization implementations.

\begin{figure}[ht]
    \centering
    \includegraphics[width=\linewidth]{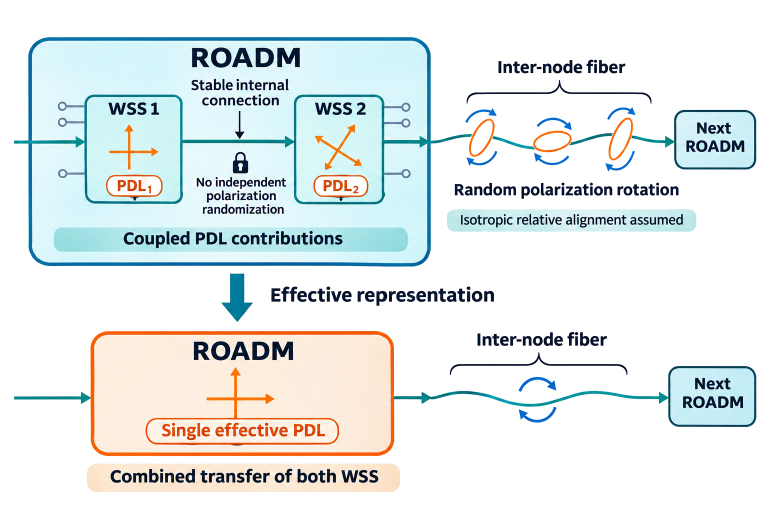}
    \caption{\ac{PDL} coupling within a \ac{ROADM} and equivalent hinge model based representation.}
    \label{fig:WSS}
\end{figure}

\section{MODELING}
\label{sec:modeling}

In this section, we develop statistical models to obtain the \ac{PDL}-induced \ac{SNR} \ac{PDF}, from which the \ac{PDL} margin can be computed by tail integration according to the desired outage probability.
The key feature in this derivation is the hypothesis of \ac{MIMO} equalization, which requires a deep rethinking of the channel model with respect to \cite{Miotto2026Exact,Miotto2026Disaggregable,Miotto2026Analytical}. We start from a vector channel; therefore, for each \ac{PDL} element, the effect of \ac{PDL} is represented by a random-rotated Jones matrix~\cite{Jones1941New} rather than a simple random attenuation.

After defining what is intended with "\ac{PDL} element" and the corresponding per-device \ac{PDL} magnitude, we derive the statistical expression of the \ac{SNR} in the case of \ac{MIMO} \ac{ZFE} by studying the received noise covariance matrix statistics. Given the new statistical law for the post-equalization \ac{SNR}, we adapt the exact formula of \cite{Miotto2026Exact} and the moment-matching-based formulas of \cite{Miotto2026Disaggregable,Miotto2026Analytical} to compute the \ac{PDL}-induced \ac{SNR} \ac{PDF} for both deterministic and statistical per-device \ac{PDL} magnitude.
Finally, we switch from \ac{MIMO} \ac{ZFE} to \ac{MIMO} \ac{MMSEE}, adapting the statistical \ac{SNR} expression and establishing a backward propagation for the trace and determinant of the received noise covariance matrix to derive the corresponding exact formula for the \ac{PDL}-induced \ac{SNR} \ac{PDF}.

In both \ac{MIMO} \ac{ZFE} and \ac{MMSEE}, the analysis of the received noise covariance matrix is the key to derive the statistical expression of the \ac{SNR}, based on which the \ac{SNR} \ac{PDF} can be computed. In the literature, there has been a previous attempt to characterize the statistics of the received noise covariance matrix~\cite{Zhou2023Exact}, but the analysis focused on amplified links with limited \ac{PDL} magnitude, supposing the \ac{PDL} as continuously distributed along the optical link. Our approach instead focuses on the hinge model, with the \ac{PDL} concentrated in specific hinges and with arbitrary per-device magnitude.

\subsection{Per-device PDL Magnitude Modeling}
\label{sec:per_dev_pdl}

Before starting the derivation of the \ac{PDL}-induced \ac{SNR} distribution in the case of \ac{MIMO} equalization, it is necessary to focus on the modeling of per-device \ac{PDL} magnitude. A common choice would be to consider all the individual \acp{WSS} as \ac{PDL} devices. Nevertheless, within a \ac{ROADM}, the connections between \acp{WSS} are generally stable, and the polarization random rotations are limited; therefore, the \ac{PDL} is coupled. This situation is depicted in \autoref{fig:WSS}, where it can be seen that the isotropy hypothesis of the hinge model~\cite{Zarkosvky2020Statistical} is not met if we consider the internal \acp{WSS} of a \ac{ROADM} as distinct \ac{PDL} elements. 
The statistical coupling among \ac{WSS} was experimentally observed in \cite{Miotto2026Analytical}, where the absence of polarization scramblers between two \acp{WSS} led the final \ac{SNR} margin prediction based on the hinge model isotropy to be conservative.
Indeed, it is possible to define a common \ac{PDL}, which combines the effects of different \acp{WSS} contributions. For this reason, we refer to \acp{ROADM} as "\ac{PDL} elements/devices" because the isotropy due to random polarization rotations is reasonable only considering the optical links connecting \acp{ROADM}.

\begin{figure}[ht]
    \centering
    \includegraphics[width=\linewidth]{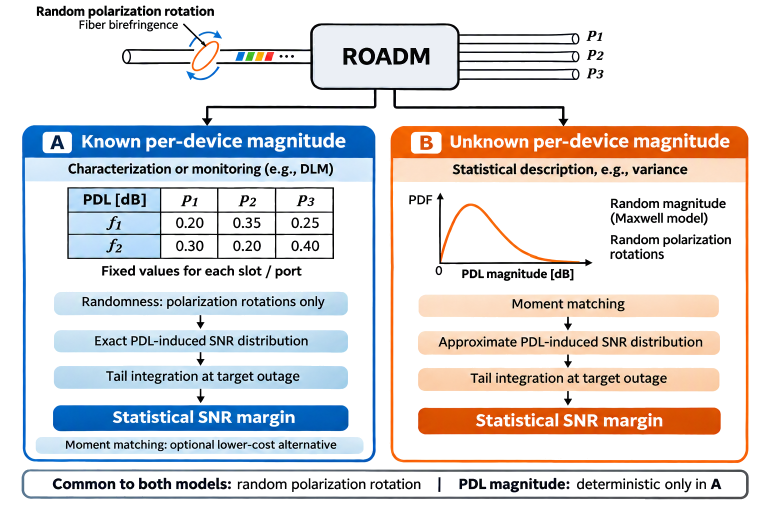}
    \caption{Two approaches to modeling per-device \ac{PDL} magnitude: (a)~deterministic; (b)~statistical.}
    \label{fig:per_device_PDL}
\end{figure}

After defining the \ac{PDL} device, there is a need to model the \ac{PDL} magnitude that it is introducing. This value is the ratio between the maximum and minimum loss ($l_{max}$ and $l_{min}$, respectively) that the optical signal experiences while crossing the \ac{PDL} device for all the possible input states of polarization:
\begin{equation}
    \mathrm{PDL}_i=10\log_{10}\left( \frac{l_{max}}{l_{min}} \right)
\end{equation}
where the $i$ subscript stands for the i-th \ac{PDL} element in the optical link. The value of $\mathrm{PDL}_i$ can be experimentally characterized or monitored~\cite{Takahashi2024Monitoring}, but is frequency and port dependent. Therefore, for each channel crossing the same \ac{ROADM}, depending also on the selected port, the \ac{PDL} magnitude is in general different. Supposing to have a table with all the \ac{PDL} magnitudes for all the possible port-frequency combinations, the actual loss will still be random, because of the random input state of polarization due to fiber birefringence. This modeling approach is the most common, and was assumed in~\cite{Miotto2026Exact,Miotto2026Closed,Miotto2026Analytical}. Alternatively, if the exact knowledge of the per-device \ac{PDL} is not detailed it is possible to consider the \ac{PDL} magnitude as statistical. Experimental measurement campaigns have been carried out, characterizing the \ac{PDL} magnitude of \acp{WSS} changing the frequency, port and attenuation configurations~\cite{DAmico2022Statistical,DAmico2023Experimental,Borraccini2023WSSPDL}, and in \cite{Miotto2025Statistical} the impact of different frequency-port combinations on the \ac{PDL}-induced \ac{SNR} distribution was experimentally investigated for the first time, claiming the need of statistical modeling of the \ac{PDL} magnitude itself, other than the randomness due to polarization rotations. Experimental distributions suggest that the randomness of the \ac{PDL} magnitude can be modeled with a Maxwellian random variable, which is the key assumption in \cite{Miotto2026Disaggregable}. The two alternatives to per-device \ac{PDL} magnitude modeling are provided in \autoref{fig:per_device_PDL}. In this work we will adopt both in the case of \ac{MIMO} \ac{ZFE}, while we will assume characterized per-device \ac{PDL} magnitude to derive the model with \ac{MIMO} \ac{MMSEE}.  

\begin{figure*}[ht]
\centering
\includegraphics[width=\textwidth]{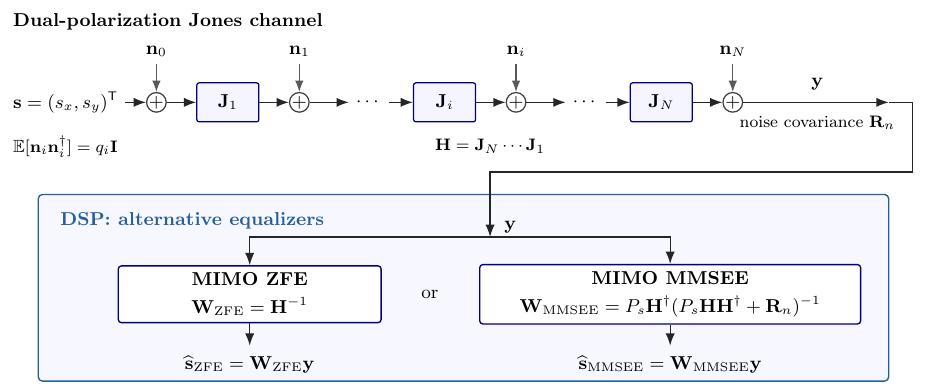}
\caption{Dual-polarization vector channel with distributed additive noise. Each signal carries two complex polarization components, and each $\mathbf J_i$ is a $2\times2$ Jones matrix. Independent noise $\mathbf n_i$ with covariance $q_i\mathbf I$ is added at plane $i$. The \ac{DSP} implements either \ac{MIMO} \ac{ZFE} or \ac{MIMO} \ac{MMSEE}; the two branches are alternative receiver models. Here $\mathbf H=\mathbf J_N\cdots\mathbf J_1$, and $\mathbf R_n$ is the received-noise covariance in~\eqref{eq:Rn}.}
\label{fig:channel}
\end{figure*}

\subsection{Channel and Receiver Assumptions}
\label{sec:channel}
We consider $N$ \ac{PDL} elements, constant over a block of transmitted symbols. Per-device \ac{PDL} magnitudes $\mathrm{PDL}_i$ are fixed in the exact \ac{PDF} derivations; Section~\ref{sec:modeling}-\ref{sec:zfe}-\ref{sec:statistical_pdl} introduces uncertainty in those magnitudes. The $i$-th Jones matrix is represented by
\begin{align}
 \mathbf J_i&=\mathbf P_i^{1/2},&
 \mathbf P_i&=\I+\gamma_i\widehat{\mathbf a}_i\cdot\bm\sigma,\label{eq:hinge}\\
 \gamma_i&=\tanh\!\left(\frac{\ln10}{20}\,\mathrm{PDL}_i\right),&&0\le\gamma_i<1,\nonumber
\end{align}
where the per-device $\mathrm{PDL}_i$ is in dB, $\bm\sigma$ is a vector containing the Pauli matrices, and the unit vectors $\widehat{\mathbf a}_i$ denote the \ac{PDL} axis of element \(i\) and are independent and uniform on the Poincar\'e sphere. The positive Hermitian representation, which is the consequence of the definition of $\mathbf J_i$ from the power transfer matrix, absorbs independent polarization rotations into the isotropic axes of $\widehat{\mathbf a}_i$, as in the hinge model~\cite{Zarkosvky2020Statistical}.

Here, the power matrix has $\tr\mathbf P_i=2$; common attenuation and gain are accounted for separately. 
This choice for the trace is common in past literature~\cite{Dou2011Analysis,Serena2020Enhanced,Cartledge2021Estimating,Cartledge2021Impact,Cartledge2022Outage,Miotto2026Closed,Miotto2026Disaggregable,Miotto2026Analytical}. According to Section~\ref{sec:modeling}-\ref{sec:per_dev_pdl}, this means that the amplifiers internal to a \ac{ROADM} are restoring the overall dual-polarization power of the optical signal, but they are not acting on the imbalance among the tributaries due to the \ac{PDL}.
Appendix~\ref{app:jones} explains this normalization and the distinction between $\mathbf J_i^\dagger\mathbf J_i$ and $\mathbf J_i\mathbf J_i^\dagger$.

Let $\mathbf H_i=\mathbf J_i\cdots\mathbf J_1$, with $\mathbf H_0=\I$, and write $\mathbf H=\mathbf H_N$. The zero-mean transmitted vector $\mathbf s\in\mathbb C^2$ satisfies $\E[\mathbf s\mathbf s^\dagger]=P_s\I$, with $P_s>0$. A zero-mean noise vector $\mathbf n_i$ with covariance matrix $q_i\I$ is injected after the element $i$, due to optical amplification; $i=0$ denotes the input plane. The term $q_N$ can account for both the \ac{ASE} noise of the last amplified link, and \ac{TRx} impairments. The noise vectors are mutually independent, independent of the symbols and hinge orientations, and spectrally white over the signal band. All $q_i\ge0$, and $q_N>0$. Under ideal Nyquist reception, the symbol observation is
\begin{equation}
 \mathbf y=\mathbf H\mathbf s+
 \sum_{i=0}^N\mathbf H\mathbf H_i^{-1}\mathbf n_i.\label{eq:received}
\end{equation}
The product $\mathbf H\mathbf H_i^{-1}$ propagates noise from the plane $i$ through the remaining elements. The received noise covariance before equalization is
\begin{equation}
 \mathbf R_n=\sum_{i=0}^Nq_i
 (\mathbf H\mathbf H_i^{-1})(\mathbf H\mathbf H_i^{-1})^\dagger.\label{eq:Rn}
\end{equation}
Throughout the receiver analysis, expectations are taken over symbols and noise for a fixed Jones realization. The \ac{SNR} distribution subsequently averages over the random hinge orientations. Only second-order symbol statistics are required, so the receiver formulas also apply to independent \ac{QAM} tributaries.
Figure~\ref{fig:channel} summarizes the vector channel and the two linear receivers. The analytical model isolates the \ac{PDL} effect under ideal timing and carrier alignment; polarization-mode dispersion, chromatic dispersion, optical filtering, and Kerr effects are outside its scope.

\subsection{MIMO Zero Forcing Equalizer}
\label{sec:zfe}

In this section, we assume that the Equalizer applies a correction by inverting the channel matrix. The first step is to compute the corresponding statistical \ac{SNR} expression, which is a function of random variables whose statistical characterization depends on the statistics of the post-equalization noise covariance matrix. The adaptation of the formulas for computing the \ac{SNR} \ac{PDF} follows smoothly.

\subsubsection{Derivation of the post-equalization SNR expression}
An ideal zero-forcing equalizer applies $\mathbf W_{\rm ZFE}=\mathbf H^{-1}$ to the received signal described by equation~\eqref{eq:received}. Then, the post-equalization signal becomes
\begin{equation}
 \widehat{\mathbf s}_{\mathrm{ZFE}}=\mathbf s+\sum_{i=0}^N\mathbf H_i^{-1}\mathbf n_i,
 \label{eq:zf}
\end{equation}
and the post-equalization noise covariance matrix is:
\begin{equation}
 \C=\mathbf H^{-1}\mathbf R_n\mathbf H^{-\dagger}
 =\sum_{i=0}^Nq_i(\mathbf H_i^\dagger\mathbf H_i)^{-1}.\label{eq:C}
\end{equation}
The post-equalization \ac{SNR} for either tributary $p\in\{x,y\}$ is determined by the diagonal elements of the receiver noise covariance matrix\cite{Tse2005Fundamentals}:
\begin{equation}
    \label{eq:snr_ZFE}
    \mathrm{SNR}_{p,\rm ZFE}=\frac{P_s}{C_{pp}}.
\end{equation}
We now express $C_{pp}$ in terms of simpler random variables.

Let $\mathbf e_p$ select the tributary $p$ and define
\begin{equation}
 \mathbf v_{p,i}=\mathbf H_i^{-\dagger}\mathbf e_p
 =\mathbf J_i^{-\dagger}\mathbf v_{p,i-1},\qquad
 \mathbf v_{p,0}=\mathbf e_p.\label{eq:dual}
\end{equation}
We can rewrite $C_{pp}$ as
\begin{equation}
    C_{pp}=\sum_{i=0}^Nq_i\|\mathbf v_{p,i}\|^2
\end{equation}
The $i$th term of $C_{pp}$ is $q_i\|\mathbf v_{p,i}\|^2$. We focus on its multiplicative change, which is
\begin{align}
 U_{p,i}
 &=\frac{\|\mathbf v_{p,i}\|^2}{\|\mathbf v_{p,i-1}\|^2}
 =\frac{\mathbf v_{p,i-1}^\dagger\mathbf P_i^{-1}\mathbf v_{p,i-1}}
 {\|\mathbf v_{p,i-1}\|^2}\nonumber\\
 &=\frac{1-\gamma_i\mu_{p,i}}{1-\gamma_i^2}.\label{eq:factor}
\end{align}
Here, $\mu_{p,i}$ is the dot product of $\widehat{\mathbf a}_i$ with the unit Stokes vector of $\mathbf v_{p,i-1}$; Appendix~\ref{app:jones} defines that vector and gives $\mathbf P_i^{-1}$. From now on, we will refer to it as $\mu_i$, but we stress that there are two different realizations for the two polarization tributaries, which are correlated. Conditional on every upstream matrix, the vector $\mathbf v_{p,i-1}$ is fixed while $\widehat{\mathbf a}_i$ remains isotropic and independent. The cosine of their angle is consequently uniform on $[-1,1]$. Since this conditional distribution does not depend on the upstream history, the factors are independent along a fixed tributary:
\begin{equation}
 U_{p,i}=U_i\sim\Unif\left(\frac1{1+\gamma_i},\frac1{1-\gamma_i}\right),\label{eq:Ulaw}
\end{equation}
where, for a given polarization tributary $p$, we omit the subscript in $U_{p,i}$ for simpler notation. We recall that the realizations of $U_i$ are distinct and correlated for the two tributary axes.

The uniform law is the two-dimensional complex Hermitian quadratic-form law~\cite{Dunkl2011Numerical}; isotropy makes it applicable conditionally at each hinge. Substituting the successive norm ratios of~\eqref{eq:factor} in~\eqref{eq:snr_ZFE} yields the statistical \ac{SNR} expression:
\begin{equation}
    \label{eq:zfscalar}
    \mathrm{SNR}^{-1}_{p,\rm ZFE}=\frac{1}{P_s}\left(q_0+\sum_{i=1}^Nq_i\prod_{k=1}^iU_k\right) .
\end{equation}
The two physical tributaries have the same marginal law, but are generally correlated. Equation~\eqref{eq:zfscalar} is a key result of this work, and it is important to note the differences compared to the expression for the \ac{SNR} with scalar \ac{ZFE} of previous works~\cite{Miotto2026Exact,Miotto2026Disaggregable,Miotto2026Analytical}. Its structure is the same as Equation (4) in~\cite{Miotto2026Exact}, Equation (14) in~\cite{Miotto2026Disaggregable} and Equation (4) in~\cite{Miotto2026Analytical}. The difference is that in previous works, the random variables, named $A_i$, represented random per-polarization scalar attenuations.
In the present normalization ($\tr\mathbf P_i=2$), $A_i\sim\Unif(1-\gamma_i,1+\gamma_i)$, whereas $A_i^{-1}$ has density $f_{A_i^{-1}}(x)=1/(2\gamma_i x^2)$ on the interval in~\eqref{eq:Ulaw}. A uniform inverse-channel factor $U_i$ and the reciprocal of a uniform forward factor $A_i^{-1}$ are therefore distinct. For example, coupling them through the same $\mu_i\sim\Unif(-1,1)$ gives
\begin{equation}
 \frac{1-\gamma_i\mu_i}{1-\gamma_i^2}
 -\frac1{1+\gamma_i\mu_i}
 =\frac{\gamma_i^2(1-\mu_i^2)}{(1-\gamma_i^2)(1+\gamma_i\mu_i)}\ge0.\label{eq:scalarorder}
\end{equation}
For the same local noise budget, Scalar ZFE therefore predicts a stochastically higher SNR than MIMO ZFE. The two local factors agree to first order in \( \gamma_i\): their nonnegative difference is \(\gamma_i^2(1-\mu_i^2)+O(\gamma_i^3)\). Thus, the scalar \ac{ZFE} law can closely approximate \ac{MIMO} \ac{ZFE} for a finite cascade of weak \ac{PDL} elements, which may help explain its reasonable performance in low \ac{PDL} experimental validations~\cite{Miotto2026Analytical}. The discrepancy can accumulate along the link and become consequential at larger \ac{PDL}, particularly for outage predictions. 

\subsubsection{Adaptation of the exact PDF formula}
The change of variables construction for the exact \ac{SNR} \ac{PDF} of~\cite{Miotto2026Exact} applies after replacing its local multiplier law. To retain a single scalar recursion for both density and moments, we write:
\begin{equation}
 V_i=U_i\cdot(q_i+V_{i+1}),\quad V_{N+1}=0,\qquad
 C_{pp}\overset{d}{=}q_0+V_1.\label{eq:Vi}
\end{equation}
Let $f_i$ be the density of $V_i$. Conditional on $V_{i+1}=w$, $V_i$ is uniform between $(q_i+w)/(1+\gamma_i)$ and $(q_i+w)/(1-\gamma_i)$. Integrating this conditional density gives, for $v>0$ and $\gamma_i>0$,
\begin{equation}
 f_i(v)=\frac{1-\gamma_i^2}{2\gamma_i}
 \int_{(1-\gamma_i)v-q_i}^{(1+\gamma_i)v-q_i}
 \frac{f_{i+1}(w)}{q_i+w}\,dw,\label{eq:exactzf}
\end{equation}
with the integrand zero outside the support of $V_{i+1}$. The terminal law $V_N=q_NU_N$ is known analytically: it is uniform for $\gamma_N>0$ and an atom for $\gamma_N=0$. At any zero-PDL stage, the step is simply $V_i=q_i+V_{i+1}$, including any point masses.

For comparison, the formula for the scalar \ac{ZFE} model of~\cite{Miotto2026Exact} has the same integration limits but different kernel:
\begin{equation}
 f_i^{\rm Scalar}(v)=\frac1{2\gamma_i v^2}
 \int_{(1-\gamma_i)v-q_i}^{(1+\gamma_i)v-q_i}
 (q_i+w)f_{i+1}^{\rm Scalar}(w)\,dw.\label{eq:exactscalar}
\end{equation}
Equations~\eqref{eq:exactzf} and~\eqref{eq:exactscalar} expose the required adaptation: the local probability law changes the integration kernel. A normalization change alone is insufficient. Finally,
\begin{equation}
 f_{\mathrm{SNR}_{p,\rm ZFE}}(z)
 =\frac{P_s}{z^2}f_1(P_s/z-q_0),\qquad z>0,\label{eq:zfPDF}
\end{equation}
where the density is zero when its argument lies outside the support.

\subsubsection{moment-matching with deterministic per-device PDL}
\label{sec:mm_deterministic_pdl}
We adapt the conditional-moment construction of~\cite[Sec.~II-B.2]{Miotto2026Analytical}, based on log-skew-normal approximation of the post-equalization \ac{SNR} \ac{PDF}. Its scalar moments are replaced by the \ac{MIMO} \ac{ZFE} moments:
\begin{equation}
 \E[U_i^r]=
 \frac{\left( \frac{1}{1-\gamma_i} \right)^{r+1}-\left( \frac{1}{1+\gamma_i} \right)^{r+1}}
 {(r+1)\left( \frac{1}{1-\gamma_i} - \frac{1}{1+\gamma_i} \right)},\quad r=1,2,3,\label{eq:Umom}
\end{equation}
with value one at zero \ac{PDL}. Independence in~\eqref{eq:Vi} gives the exact backward moment recursion:
\begin{equation}
 m_{r,i}=\E[U_i^r]\sum_{j=0}^r{\binom{r}{j}}
 q_i^{r-j}m_{j,i+1},\qquad m_{r,i}=\E[V_i^r],\label{eq:mom}
\end{equation}
initialized by $m_{0,i}=1$ and $m_{r,N+1}=0$ for $r>0$. In \cite{Miotto2026Disaggregable} $r=1,2,3$. Each element contributes its deterministic \ac{PDL} magnitude and injection-plane noise power. The recursion retains the finite-cascade correlations without a central-limit approximation.

We approximate $V_1$ given in Equation~\eqref{eq:Vi} by $\exp(W_{SN})$, where $W_{SN}$ is skew-normal with location $\xi$, scale $\omega>0$, and shape $\alpha$ as the target unknowns, gives the three moment-matching conditions
\begin{equation}
 m_{r,1}=2e^{r\xi+r^2\omega^2/2}
 \Phi\!\left(\frac{r\omega\alpha}{\sqrt{1+\alpha^2}}\right),
 \qquad r=1,2,3,\label{eq:lsnmatch}
\end{equation}
where $\Phi$ and $\phi$ denote the standard normal \ac{CDF} and density. With:
\begin{equation}
 \ell(v)=\frac{2}{\omega v}
 \phi\!\left(\frac{\ln v-\xi}{\omega}\right)
 \Phi\!\left(\alpha\frac{\ln v-\xi}{\omega}\right),\quad v>0,\label{eq:lsnpdf}
\end{equation}
the approximate \ac{SNR} density follows by replacing $f_1$ with $\ell$ in~\eqref{eq:zfPDF}, retaining the deterministic shift $q_0$. Moment propagation is exact, whereas the fitted density is approximate. We retain the untruncated fit to preserve its three matched raw moments; the subsequent finite-support normalization used in~\cite{Miotto2026Analytical} is not applied here. Section~\ref{sec:validation} quantifies the resulting distributional and tail errors.

\subsubsection{Moment-matching with statistical per-device PDL}
\label{sec:statistical_pdl}
Following the device-uncertainty model of~\cite{Miotto2026Disaggregable}, let the \ac{PDL} magnitude $X_i$ in dB have a Maxwell density:
\begin{align}
 f_{X_i}(x)&=\sqrt{\frac2\pi}\frac{x^2}{a_i^3}
 \exp\!\left(-\frac{x^2}{2a_i^2}\right),\quad x\ge0,\label{eq:maxwell_prior}\\
 a_i&=\frac{\sigma_{\rm PDL,i}}{\sqrt{3-8/\pi}},\nonumber
\end{align}
where $\sigma_{\rm PDL,i}$ is the standard deviation in dB. The magnitudes are independent between devices and independent of the isotropic orientations; the noise powers $q_i$ remain deterministic. Different devices may have different values of $\sigma_{\rm PDL,i}$.

Set $\gamma_i=\tanh[(\ln10/20)X_i]$. The uniform law~\eqref{eq:Ulaw} now holds conditionally on $X_i$, and the unconditional law of $U_i$ is a mixture. The local moments are obtained by averaging~\eqref{eq:Umom} over~\eqref{eq:maxwell_prior}. Explicitly,
\begin{equation}
\begin{aligned}
 \E[U_i]&=\E_{X_i}\!\left[\frac1{1-\gamma_i^2}\right],\\
 \E[U_i^2]&=\E_{X_i}\!\left[\frac{1+\gamma_i^2/3}{(1-\gamma_i^2)^2}\right],\\
 \E[U_i^3]&=\E_{X_i}\!\left[\frac{1+\gamma_i^2}{(1-\gamma_i^2)^3}\right].
\end{aligned}\label{eq:maxwell_moments}
\end{equation}
Each expectation is a one-dimensional integral against the corresponding device density. These moments are finite for the untruncated Maxwell law in dB: their conditional expressions grow at most exponentially in $X_i$, whereas the prior has a Gaussian tail.

The factors $U_i$ remain independent, so~\eqref{eq:mom} propagates their unconditional moments exactly. Equations~\eqref{eq:lsnmatch}--\eqref{eq:lsnpdf} then yield the approximation with the same deterministic shift $q_0$. Averaging the conditional density formulas would instead require integration over all device magnitudes.

\subsection{MIMO Minimum Mean Square Error Equalizer}
\label{sec:mmsee}
The derivation in the case of \ac{MIMO} \ac{MMSEE} is more challenging than \ac{MIMO} \ac{ZFE}. This is because the residual polarization mixing leads to more complex expressions for the estimation error covariance and the per-polarization \ac{SNR}. We show that it is possible to express such covariance in terms of the elements of the covariance matrix $\C$ of Equation \eqref{eq:C}. Then, we derive the statistical expression of the \ac{SNR} conditioned to the propagation of the trace and the determinant of $\C$, and consequently we recursively apply the law of total probability to obtain the exact formula for the per-polarization tributary \ac{SNR} \ac{PDF}.

\subsubsection{Derivation of post-equalization SNR}
The ideal linear \ac{MMSEE} minimizes $\E\|\mathbf s-\hat{\mathbf{s}}_{\mathrm{MMSEE}} \|^2$, where $\hat{\mathbf{s}}_{\mathrm{MMSEE}}=\mathbf W_{\mathrm{MMSEE}}\cdot \mathbf y$ and $\mathbf{y}$ are defined in \eqref{eq:received}. With $\mathbf R_n$ defined in~\eqref{eq:Rn}, its Wiener matrix is~\cite{Savory2010Digital}:
\begin{align}
 \mathbf W_{\rm MMSEE}
 &=P_s\mathbf H^\dagger(P_s\mathbf H\mathbf H^\dagger+\mathbf R_n)^{-1}\nonumber\\
 &=P_s(P_s\I+\C)^{-1}\mathbf H^{-1}.\label{eq:Wmmse}
\end{align}
Unlike \ac{ZFE}, this receiver may leave residual cross-polarization mixing. In this section, the per-tributary \ac{SNR} includes that mixing in the denominator.

We define the normalized estimation-error covariance:
\begin{equation}
 \mathbf M=\frac{\E[(\mathbf s-\widehat{\mathbf s}_{\mathrm{MMSEE}})(\mathbf s-\widehat{\mathbf s}_{\mathrm{MMSEE}})^\dagger]}{P_s}
 =\C(\C+P_s\I)^{-1}.\label{eq:M}
\end{equation}
Notably, $\mathbf M$ is a function of $\C$, which simplifies the analysis. The detailed derivation of \eqref{eq:M} is provided in Appendix \ref{app:mimo_mmsee}-\ref{app:mmsee_error_covariance}. The signal transfer is $\mathbf W_{\rm MMSEE}\mathbf H=\I-\mathbf M$. On the tributary $p$, the desired signal power is $P_s(1-M_{pp})^2$, while the sum of the output noise and the other tributary's mixing is $P_s M_{pp}(1-M_{pp})$. These two identities follow by expanding~\eqref{eq:Wmmse} using independent equal-power inputs. Their ratio gives the standard linear \ac{MMSEE} \ac{SNR} relation~\cite{Tse2005Fundamentals}:
\begin{equation}
 \mathrm{SNR}_{p,\rm MMSEE}=\frac1{M_{pp}}-1
 =\frac{P_s}{C_{pp}-|C_{p\bar p}|^2/(P_s+C_{\bar p\bar p})},\label{eq:gammaMM}
\end{equation}
where $\bar p$ denotes the other tributary. Appendix~\ref{app:mimo_mmsee}-\ref{app:mmsee_output_powers} contains the full derivation of \eqref{eq:gammaMM}. Unlike \ac{MIMO} \ac{ZFE}, 
the off-diagonal noise covariance affects the \ac{SNR} even in the absence of temporal inter-symbol interference. For each channel, $\mathrm{SNR}_{p,\rm MMSEE}\ge\mathrm{SNR}_{p,\rm ZFE}$, with equality when $C_{xy}=0$. This distinction and the conservativeness of \ac{ZFE} will be discussed in more detail in the validation section.

\subsubsection{Backward propagation of the half-trace and determinant of \textbf{C}}
Equation~\eqref{eq:gammaMM} shows that the \ac{MMSEE} \ac{SNR} can be expressed as a function of the post-equalization \ac{ZFE} noise covariance $\mathbf C$, including its off-diagonal entries. We first determine the statistics of its eigenvalues and then account for their random orientation relative to the two transmitted polarizations.
For a $2\times2$ Hermitian matrix, its eigenvalues are specified by the trace and determinant; the orientation is averaged out below.

Let $\mathbf C_i$ be the covariance of the noise added at the planes
$i,\ldots,N$, referred backwards to the plane $i$. At the last plane,
only the local isotropic noise is present. To move from plane $i$ to
plane $i-1$, we propagate this covariance backwards through $\mathbf J_i$
and add the independent noise generated at the plane $i-1$:
\begin{equation}
\label{eq:bkwrd_cov}
\begin{aligned}
\mathbf C_N&=q_N\mathbf I,\\
\mathbf C_{i-1}&=q_{i-1}\mathbf I
+\mathbf J_i^{-1}\mathbf C_i\mathbf J_i^{-\dagger}.
\end{aligned}
\end{equation}
After the last backward step, $\mathbf C_0=\mathbf C$ of \eqref{eq:C}.
This construction is useful because $\mathbf C_i$ depends only on
downstream hinges and is therefore independent of $\mathbf J_i$.
Moreover, the isotropic terminal covariance and the independent,
isotropically oriented hinges make the law of each $\mathbf C_i$
invariant under a common polarization rotation. Consequently, its
eigenvector axis is uniformly oriented when its eigenvalues are fixed. We can then write the Pauli decomposition of $\C_i$:
\begin{equation}
    \C_i=t_i\I+\mathbf c_i\cdot\bm\sigma ,
\end{equation}
and we defined the two invariants
\begin{equation}
\begin{aligned}
\label{eq:invariants}
t_i&=\tfrac12\operatorname{tr}\mathbf C_i,&
d_i&=\det\mathbf C_i,\\
t_N&=q_N,&d_N&=q_N^2.
\end{aligned}
\end{equation}
The eigenvalues of $\mathbf C_i$ are $t_i\pm c_i$, where
$c_i=||\mathbf c_i||=\sqrt{t_i^2-d_i}$. Thus $c_i$ measures the imbalance between its noise eigenvalues. 

If we focus on the term $\mathbf J_i^{-1}\mathbf C_i\mathbf J_i^{-\dagger}$ in \eqref{eq:bkwrd_cov}, we can apply a technique similar to the one we adopted in \eqref{eq:factor} for the \ac{MIMO} \ac{ZFE}. In that case, we were analyzing the relationship between the orientation of a polarization vector and the $i$-th \ac{PDL} power transfer matrix. Here, we can relate the orientations of the $i$-th Jones matrix and the accumulated noise covariance $\C_i$.

The vector $\hat{\mathbf c}_i=\mathbf{c}_i/c_i$ denotes the orientation of $\C_i$ in the Stokes space when $c_i>0$, and let $\hat{\mathbf a}_i$ denote the axis of the $i$-th \ac{PDL} element. As in \eqref{eq:factor}, the cosine $\eta_i=\hat{\mathbf c}_i\cdot\hat{\mathbf a}_i$ is uniform on $[-1,1]$: conditional on the entire downstream covariance, $\hat{\mathbf a}_i$ remains independent and isotropic. Its conditional law does not depend on that covariance, so successive $\eta_i$ can be used as independent uniform variables.

Using $\mathbf J_i\mathbf J_i^\dagger=\mathbf P_i$ and $\mathbf P_i^{-1}=(\mathbf I-
\gamma_i\hat{\mathbf a}_i\cdot\boldsymbol\sigma)/(1-\gamma_i^2)$,
the half-trace of the backwards-propagated covariance $\mathbf J_i^{-1}\mathbf C_i\mathbf J_i^{-\dagger}$ in \eqref{eq:bkwrd_cov} is $(t_i-\gamma_i c_i\eta_i)/(1-\gamma_i^2)$. Adding the local noise given by $q_{i-1}\I$ in \eqref{eq:bkwrd_cov} therefore gives:
\begin{equation}
\label{eq:tupdate}
t_{i-1}=q_{i-1}+
\frac{t_i-\gamma_i c_i\eta_i}{1-\gamma_i^2}.
\end{equation}
The trace calculation above is equivalently expressed by the
cyclic-trace identity
\begin{equation}
\operatorname{tr}(\mathbf J_i^{-1}\mathbf C_i\mathbf J_i^{-\dagger})
=\operatorname{tr}\!\left[\mathbf C_i
(\mathbf J_i\mathbf J_i^\dagger)^{-1}\right].
\end{equation}

For the determinant, looking at \eqref{eq:bkwrd_cov}, backward propagation term $\mathbf J_i^{-1}\mathbf C_i\mathbf J_i^{-\dagger}$ multiplies $d_i$ by
$(1-\gamma_i^2)^{-1}$, since $|\mathrm{det}\mathbf J_i|^2=\mathrm{det}\mathbf P_i=1-\gamma_i^2$; after adding $q_{i-1}\mathbf I$ then we can use the rule $\det(\mathbf B+q\mathbf I)=\det\mathbf B+q\operatorname{tr}\mathbf B+q^2$, for a generic matrix $\mathbf B$.
Hence:
\begin{equation}
\label{eq:dupdate}
d_{i-1}=\frac{d_i}{1-\gamma_i^2}
          +2q_{i-1}t_{i-1}-q_{i-1}^2.
\end{equation}

Equations~\eqref{eq:tupdate} and \eqref{eq:dupdate} therefore propagate all the eigenvalues information needed for the final \ac{SNR} distribution, without sampling the Jones matrices or the matrix entries of $\mathbf C_i$.

\subsubsection{Conditional SNR distribution}
After determining in the previous section the recursion laws to propagate the half-trace $t_i$ and the determinant $d_i$ of $\C_i$, we focus on expressing the post-equalization \ac{SNR} as a function conditioned to such parameters. This step is required to apply the law of total probability since $d_i$ and $t_i$ are fully statistically characterized by a set of independent uniform random variables $\eta_i$.

We set $t=t_0$, $d=d_0$ and $c=\sqrt{t^2-d}$, since we want to evaluate the \ac{SNR} for the full cascade. We first express the normalized \ac{MMSEE} error covariance $\mathbf M$ as a function of $t$ and $d$, starting from \eqref{eq:M}. Since $\mathbf C^2-2t\mathbf C+d\mathbf I=0$ and $\det(P_s\mathbf I+\mathbf C)=P_s^2+2P_st+d$, the matrix inverse of \eqref{eq:M} satisfies
\begin{equation}
    (P_s\mathbf I+\mathbf C)^{-1}=
\frac{(P_s+2t)\mathbf I-\mathbf C}{P_s^2+2P_st+d}.
\end{equation}
Consequently,
\begin{equation}
\mathbf M=\frac{P_s\mathbf C+d\mathbf I}{P_s^2+2P_st+d},
\end{equation}
and therefore:
\begin{equation}
    \label{eq:M_conditioned}
    M_{pp}=\frac{P_s C_{pp}+d}{P_s^2+2P_st+d}.
\end{equation}
For the moment, condition on $t$ and $d$,
the eigenvalues $t\pm c$ of $\C$ are now fixed, but their orientation is
still random. Projecting the uniformly oriented covariance axis
onto the fixed tributary $p$ gives $C_{pp}=t+c\nu$, with
$\nu\sim\mathcal U[-1,1]$. Thus, for $c>0$,
\begin{equation}
C_{pp}\mid(t,d)\sim\mathcal U(t-c,t+c), \qquad f_{C_{pp}|t,d}=\frac{1}{2c}.
\end{equation}
We conclude that, for fixed $t,d$, $M_{pp}$ is affine in the uniform variable $C_{pp}$.
Although only $C_{pp}$ remains random after this conditioning, the
off-diagonal covariance has not been discarded. To see this, we recall that $d=C_{pp}C_{\bar p\bar p}-|C_{p\bar p}|^2$, so the off-diagonal term of $\C$ is retained through $d$ in \eqref{eq:M_conditioned}. 

Considering \eqref{eq:gammaMM}, the \ac{MMSEE} per-tributary \ac{SNR} is
\begin{equation}
    \label{eq:SNR_vs_Cpp}
    \mathrm{SNR}_{p,\rm MMSEE}=\frac1{M_{pp}}-1=\frac{P_s^2+2P_st+d}{(P_s C_{pp}+d)}-1.
\end{equation}
Therefore, we can apply the standard procedure for determining the distribution of $\mathrm{SNR}_{p,\rm MMSEE}$ as a function of a uniform random variable $C_{pp}$. Let $z$ be a possible \ac{SNR} value. For fixed $t,d$, we invert \eqref{eq:SNR_vs_Cpp}:
\begin{equation}
\begin{aligned}
\tau_{C_{pp}}(z|t,d)&=\frac{(P_s^2+2P_st+d)/(1+z)-d}{P_s},\\
\left|\frac{\partial\tau_{C_{pp}}}{\partial z}\right|
&=\frac{P_s^2+2P_st+d}{P_s(1+z)^2}.
\end{aligned}
\end{equation}
Here, $\tau_{C_{pp}}$ is a threshold on the value of $C_{pp}$ that produces the \ac{SNR} value $z$; $C_{pp}$ remains random conditionally on $(t,d)$.
Because $z$ decreases as $C_{pp}$ increases, its support has endpoints
$P_s/(t+c)$ and $P_s/(t-c)$. Applying change-of-variables
formula to the uniform density $1/(2c)$ gives:
\begin{equation}
\begin{aligned}
\label{eq:kappa}
f_{\mathrm{SNR}_{p,MMSEE}|t,d}(z|t,d)&=\left|\frac{\partial\tau_{C_{pp}}}{\partial z}\right| \cdot f_{C_{pp}|t,d}\\
&=\frac{P_s^2+2P_st+d}{2P_s c(1+z)^2},\\
\frac{P_s}{t+c}&\le z\le\frac{P_s}{t-c}.
\end{aligned}
\end{equation}
Outside the stated interval, $f_{\mathrm{SNR}_{p,MMSEE}|t,d}(z|t,d)=0$.
Likewise, $\mathrm{SNR}_{p,MMSEE}\le z$ if and only if $C_{pp}\ge\tau_{C_{pp}}(z|t,d)$. The conditional
\ac{CDF} is the corresponding upper-tail probability of a uniform variable:
\begin{equation}
F_{\mathrm{SNR}_{p,MMSEE}|t,d}(z|t,d)=\left[
\frac{t+c-\tau_{C_{pp}}(z|t,d)}{2c}
\right]_0^1.
\end{equation}
Here, $[x]_0^1:=\min\{1,\max\{0,x\}\}$ clamps the \ac{CDF} to $[0,1]$.
At $c=0$ the two eigenvalues coincide, and there is no orientation
randomness: $\mathrm{SNR}_{p,MMSEE}=P_s/t$ with probability one. In that case
$F_{\mathrm{SNR}_{p,MMSEE}|t,d}(z|t,d)=\mathbf 1_{\{z\ge P_s/t\}}$, and the conditional law is a
point mass rather than the ordinary density in \eqref{eq:kappa}.

\subsubsection{Exact SNR probability density function}
The preceding conditional expressions for the per-tributary post-equalization \ac{SNR} hold for fixed $(t,d)$. Across channel realizations, however, these invariants also vary. For each vector of uniform random variables $\boldsymbol\eta=(\eta_1,\ldots,\eta_N)$, we start from the terminal values in \eqref{eq:invariants} and use \eqref{eq:tupdate} and \eqref{eq:dupdate} to obtain $t_0(\boldsymbol\eta)$ and $d_0(\boldsymbol\eta)$. Averaging the conditional density and the \ac{CDF} over independent uniform angles gives:
\begin{equation}
\begin{aligned}
    f_{\mathrm{SNR}_{p,\mathrm{MMSEE}}}(z)&=\\ 
    \frac{1}{2^N} \int_{[-1,1]^N} f_{\mathrm{SNR}_{p,MMSEE}|t,d} (z|&t_0(\boldsymbol\eta),d_0(\boldsymbol\eta))\mathrm d\boldsymbol\eta,
\end{aligned}
\end{equation}
\begin{equation}
\begin{aligned}
    F_{\mathrm{SNR}_{p,\mathrm{MMSEE}}}(z)&=\\ 
    \frac{1}{2^N} \int_{[-1,1]^N} F_{\mathrm{SNR}_{p,MMSEE}|t,d} (z|&t_0(\boldsymbol\eta),d_0(\boldsymbol\eta))\mathrm d\boldsymbol\eta.
\end{aligned}
\end{equation}
Here, $2^{-N}$ is the product of the uniform-angle densities.
Since $\mathbf C_N=q_N\mathbf I$, $c_N=0$, the terminal covariance has no preferred axis and $\eta_N$ does not affect the first update. Thus, $\eta_N$ is only a dummy integration variable, rather than an angle defined by a terminal covariance axis. Its integral can be performed immediately, leaving $N-1$ nontrivial integrations and the factor $2^{-(N-1)}$. If a degenerate case gives a point mass, the averaging above is understood in the sense of probability measures.

For this exact \ac{PDF} formula, direct tensor quadrature with $Q$ nodes per nontrivial integral requires $Q^{N-1}$ terminal combinations after the analytic terminal step. Reusing partial recursions reduces repeated operations but preserves this exponential node count. Accurate direct quadrature consequently becomes difficult for cascades of approximately ten elements and generally impractical for longer links under ordinary computational budgets; the precise limit depends on the quadrature order and required accuracy. This cost concerns a direct evaluation of the exact laws, not the three-moment approximation in Section~\ref{sec:modeling}-\ref{sec:zfe}-\ref{sec:mm_deterministic_pdl} and Section~\ref{sec:modeling}-\ref{sec:zfe}-\ref{sec:statistical_pdl}. Future work will investigate the integral structure to improve numerical evaluation efficiency.

\begin{figure*}[ht]
    \centering
    \includegraphics[width=0.8\linewidth]{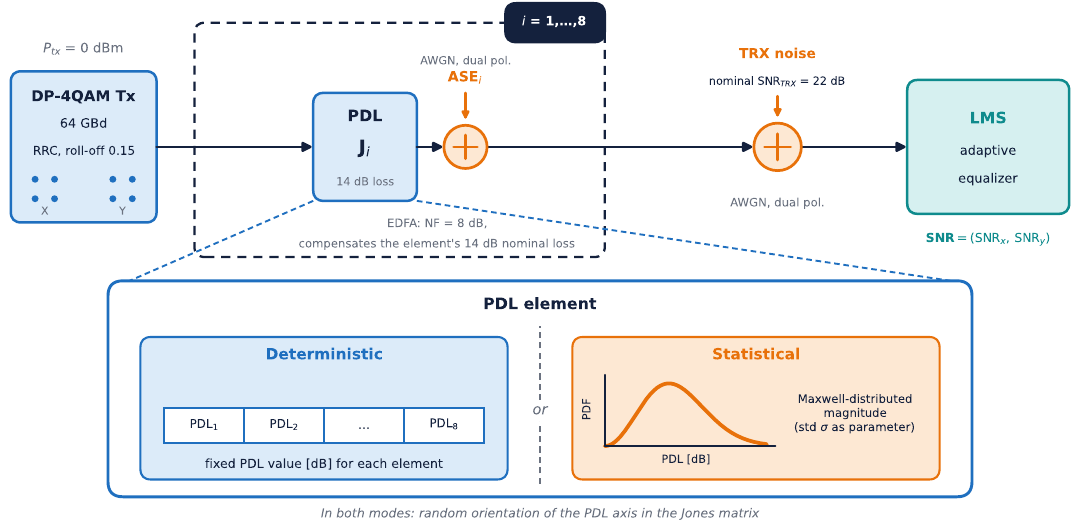}
    \caption{Time-domain simulator structure.}
    \label{fig:simulator}
\end{figure*}

\section{NUMERICAL VALIDATION}
\label{sec:validation}

In this section, we validate the statistical models derived in Section~\ref{sec:modeling}, comparing them to those proposed in \cite{Miotto2026Exact,Miotto2026Disaggregable}. We show the importance of including \ac{MIMO} equalization in our statistical framework and demonstrate that, in realistic application scenarios and stress tests, \ac{MIMO} \ac{ZFE} is effective and gives performance predictions that are close to \ac{MIMO} \ac{MMSEE} for optical links mainly impaired by \ac{PDL}, \ac{ASE} noise, and \ac{TRx} noise. Nevertheless, we do not claim that \ac{MIMO} \ac{MMSEE} is less accurate, especially for future works, where the interaction of \ac{PDL}, band limitation, and \ac{NLI} will be studied. In the comparison between scalar and \ac{MIMO} models, we show that for a low level of per-device \ac{PDL}, the cross-polarization mixing is limited; therefore, understanding why scalar models could provide accurate prediction is being validated against experiments in past works~\cite{Miotto2026Closed,Miotto2026Analytical}.

Unlike in \cite{Miotto2026Exact} and \cite{Miotto2026Disaggregable}, for validation we rely on time-domain simulations, implementing the random Jones matrix extractions in the software of \cite{Pilori2017FFSS}, rather than relying on Monte Carlo simulations based on the developed mathematical models. The main drawback of this approach is the need for computational resources and the longer time required to collect data, since time-domain simulations recreate signal propagation and require the transmission of sufficient symbols to allow the adaptive equalizer to converge. Moreover, the vectorial channel for dual polarization systems involves the sampling of randomly aligned Jones matrices and then matrix multiplications, which has already been mentioned in Section~\ref{sec:intro}-\ref{sec:review} as a source of significant time consumption. However, model-based Monte Carlo simulations are indeed highly efficient, as also demonstrated in~\cite{Tao2009Fast}, but they embed key modeling assumptions from which we wanted to remain independent, limiting to include in the time-domain simulator only the sampling of isotropic Jones matrices as assumed in the \ac{PDL} hinge model~\cite{Zarkosvky2020Statistical}. 

Notably, the time-domain simulator employs an adaptive two-polarization equalizer whose coefficients are learned from received samples using an \ac{LMS} algorithm update. This update targets the mean-square-error criterion, whose ideal linear solution is the Wiener \ac{MMSEE}. Unlike the analytical \ac{MMSEE} and \ac{ZFE} receivers, the simulated equalizer is not constructed from the channel matrix or the noise covariance. It therefore provides an independent implementation-level check of the predicted \ac{SNR} distributions.

To explore the possible applications of our models and discuss their strengths and limitations, we prepared four validation scenarios, which are listed in \autoref{tab:case_studies}. The first three case studies assume deterministic characterized per-device \ac{PDL} magnitude, with different regimes in terms of \ac{PDL} intensity and distribution among the elements. The final case study assumes statistical per-device \ac{PDL}, sampled from a Maxwellian distribution as previously described in Section~\ref{sec:modeling}-\ref{sec:per_dev_pdl}.

\begin{table}[ht]
    \centering
    \caption{Per-device PDL magnitudes across the case studies considered for numerical validation.}
    \label{tab:case_studies}
    \begin{tabular}{|c|c|}
        \hline
        Test & Per-device PDL [dB] \\
        \hline
        Low PDL & 0.2 \\
        High PDL & 3 \\
        Nonuniform PDL & [0.5, 2.0, 3.0, 1.2, 0.6, 0.8, 0.3, 0.2] \\
        Statistical PDL & Maxwell, $\sigma_{\mathrm{PDL}}=0.14$ dB \\
        \hline
    \end{tabular}
\end{table}

\subsection{Time-Domain Simulation Setup}

The structure of the time-domain simulator adopted as a reference for this validation is provided in \autoref{fig:simulator}.
The transmitter generates a 64-GBd dual-polarization 4-QAM signal with 0 dBm total launch power and root-raised-cosine pulse shaping with a 0.15 roll-off. The modulated waveform passes through eight cascaded \ac{PDL} elements, each represented by a Jones matrix. We consider two ways of assigning the per-device \ac{PDL} magnitude, according to Section~\ref{sec:modeling}-\ref{sec:per_dev_pdl}: a fixed value for each element, which may differ across the link, or an independent draw for each element from a Maxwell distribution. In both cases, the \ac{PDL}-axis orientation is drawn randomly and independently for every element and realization. All the tested \ac{PDL} configurations among the chosen case studies are listed in \autoref{tab:case_studies}. Each \ac{PDL} element has a nominal 14 dB loss followed by an \ac{EDFA} providing 14 dB gain with an 8 dB noise figure. The \ac{ASE} generated at each amplifier propagates through the remaining \ac{PDL} elements. At the receiver input, a separate dual-polarization Gaussian noise source represents the transceiver penalty, with a nominal transceiver \ac{SNR} of 22 dB. This value is common for commercial transceivers, and we assume it is obtained through a back-to-back characterization, as proposed in~\cite{Mano2023Modeling}. As widely demonstrated in the literature~\cite{Tao2009Fast,Dou2011Analysis,DAmico2023Experimental,Miotto2026Analytical}, the final noise contribution in the line has a substantial effect on the \ac{PDL}-induced \ac{SNR} distribution. Finally, a 64-tap adaptive \ac{LMS} equalizer processes the two polarizations jointly. This tap count was chosen to isolate the \ac{PDL} penalty from limitations caused by the equalizer length, and the \ac{SNR} is evaluated after receiver processing. Although we assume no bandwidth limitations, Fig.~11 of \cite{Miotto2026Generalized}, which uses the same receiver software as our simulator, shows that a 4–8-tap \ac{LMS} equalizer incurs a residual penalty relative to ideal equalization even without filtering.

For each of the case studies listed in \autoref{tab:case_studies}, we simulated 6000 link realizations. In the case of a deterministic per-device \ac{PDL}, every link realization simulates a different alignment between the \ac{PDL} axis of the hinges due to fiber birefringence. In the case of statistical per-device \ac{PDL}, each link realization also simulates a random frequency-port combination in each \ac{PDL} element, thus sampling the per-device \ac{PDL} magnitude from the Maxwellian probability distribution, with a standard deviation of $\sigma_{\mathrm{PDL}}=0.14$ dB.

Unlike in Section~\ref{sec:modeling}, where the \ac{SNR} was expressed in linear scale, in this Section all the results are shown in terms of the post-equalization \ac{SNR} in dB scale. The conversion from linear to dB can be easily performed as
\begin{equation}
    \label{eq:snr_dB}
    \rho=10\log_{10}z, \quad f_\rho(\rho)=\frac{\ln10}{10}10^{\frac{\rho}{10}}f_z\left(10^{\frac{\rho}{10}}\right),
\end{equation}
where $z$ and $\rho$ are the \ac{SNR} in linear and dB scale, respectively, $f_z(z)$ and $f_\rho(\rho)$ are the \acp{PDF} of the \ac{SNR} in linear and dB scale respectively.


\subsection{Deterministic per-device PDL magnitude}

In the first three tests, the \ac{PDL} magnitudes are fixed, while the Jones matrix orientations vary between link realizations. The figures compare the post-equalization \ac{SNR} densities on both polarizations with the corresponding time-domain \ac{LMS} results.

\subsubsection{Low PDL regime}

\begin{figure*}[ht]
    \centering
    \includegraphics[width=0.85\linewidth]{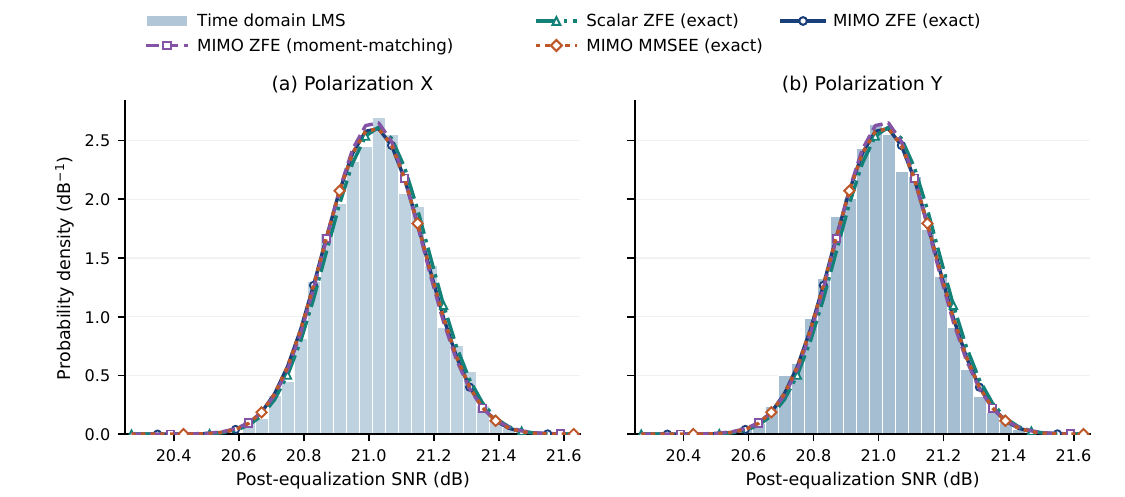}
    \caption{Post-equalization \ac{SNR} densities for eight elements with 0.2 dB of \ac{PDL} each. The scalar \ac{ZFE} and \ac{MIMO} predictions are compared with time-domain \ac{LMS} results on the X and Y polarizations.}
    \label{fig:low_pdl}
\end{figure*}

With 0.2 dB of \ac{PDL} at each of the eight elements, all the predictions in \autoref{fig:low_pdl} closely follow the simulated density. The scalar \ac{ZFE} curve is also similar to the \ac{MIMO} curves: at this level, polarization mixing has little effect on the post-equalization \ac{SNR}. This explains why scalar \ac{ZFE} provided accurate predictions in earlier experimental validations with weak \ac{PDL} and a limited number of elements~\cite{Miotto2026Analytical}.

\subsubsection{High PDL regime}

\begin{figure*}[ht]
    \centering
    \includegraphics[width=0.85\linewidth]{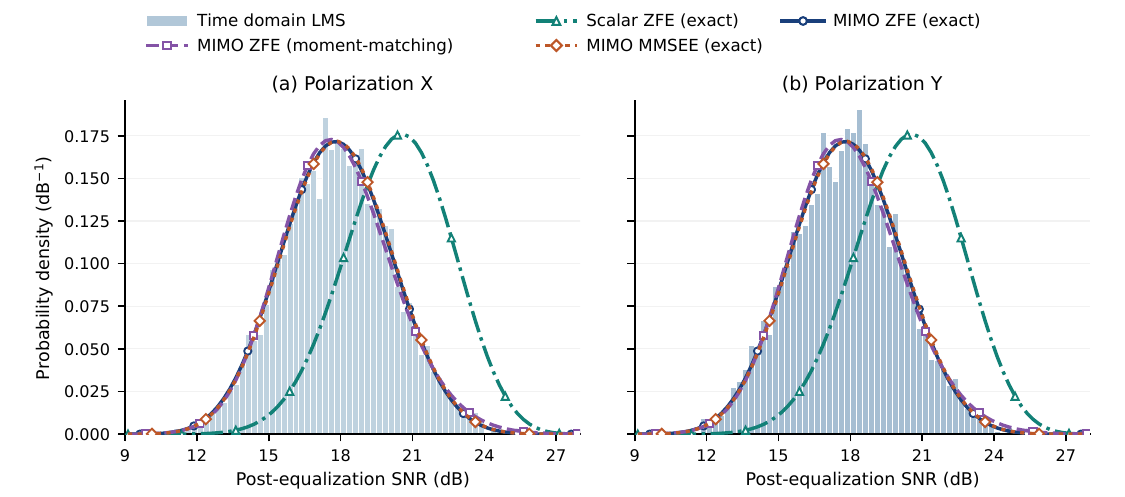}
    \caption{Post-equalization \ac{SNR} densities for eight elements with 3 dB of \ac{PDL} each. Scalar \ac{ZFE} predicts an optimistic shift relative to time-domain \ac{LMS}; the \ac{MIMO} predictions follow both polarizations.}
    \label{fig:high_pdl}
\end{figure*}

We next assigned 3 dB of \ac{PDL} to every element as a stress test. In \autoref{fig:high_pdl}, the scalar \ac{ZFE} density shifts toward higher \ac{SNR} than observed with \ac{LMS}, including in the lower tail. It therefore gives an optimistic, nonconservative prediction of the available margin. Both exact \ac{MIMO} receivers and \ac{MIMO} \ac{ZFE} moment-matching track the simulated distribution much more closely. The separation shows why the polarization mixing must be included when the accumulated \ac{PDL} is substantial.

\subsubsection{Nonuniform PDL regime}

\begin{figure*}[ht]
    \centering
    \includegraphics[width=0.85\linewidth]{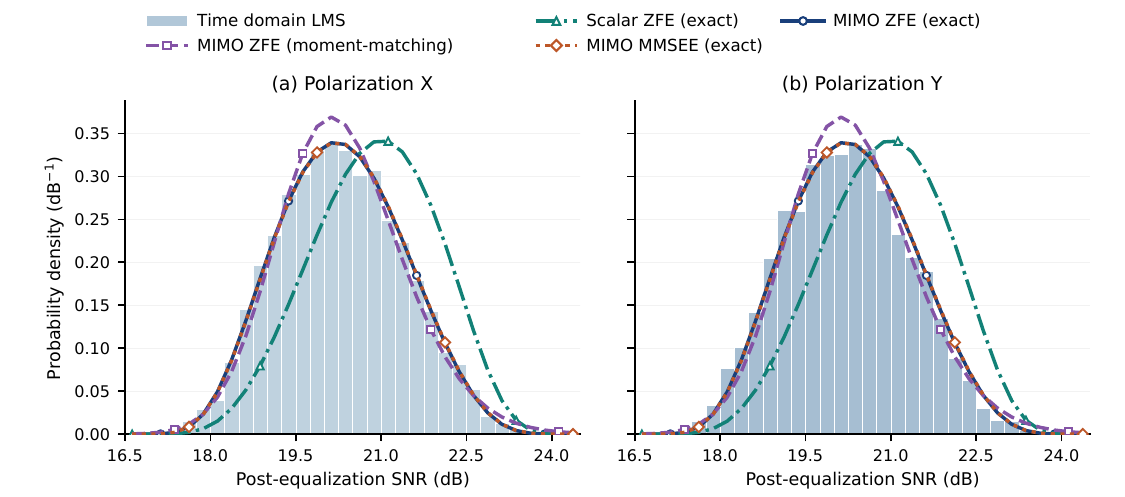}
    \caption{Post-equalization \ac{SNR} densities for the nonuniform per-device \ac{PDL} magnitudes in \autoref{tab:case_studies}. The two-polarization \ac{LMS} results are compared with scalar \ac{ZFE} and \ac{MIMO} predictions.}
    \label{fig:nonuniform_pdl}
\end{figure*}

The need for a \ac{MIMO} description is not restricted to the uniform high-\ac{PDL} stress test. We also consider a heterogeneous deployment with per-device magnitudes of $[0.5,\,2.0,\,3.0,\,1.2,\,0.6,\,0.8,\,0.3,\,0.2]$ dB: two elements have appreciably higher \ac{PDL}, while the others have lower values. Such a mixture is plausible when a lightpath traverses devices with different \ac{PDL} characteristics~\cite{Borraccini2023WSSPDL}. As shown in \autoref{fig:nonuniform_pdl}, the scalar \ac{ZFE} prediction fails to reproduce the observed density and is optimistic in the lower \ac{SNR} tail. The \ac{MIMO} models capture the distribution substantially better, so the scalar approximation cannot be relied upon for an accurate, conservative margin estimate in this case.

\subsection{Statistical per-device PDL magnitude}
\label{sec:maxwell_validation}

\begin{figure*}[ht]
    \centering
    \includegraphics[width=0.85\linewidth]{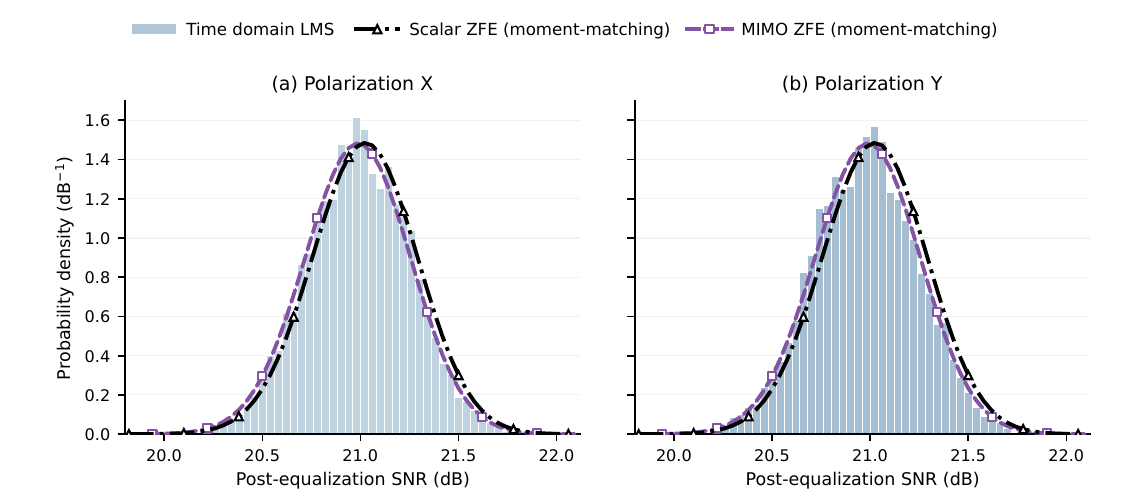}
    \caption{Post-equalization \ac{SNR} densities for independently Maxwell-distributed per-device \ac{PDL} with $\sigma_{\mathrm{PDL}}=0.14$ dB. Scalar and \ac{MIMO} \ac{ZFE} moment-matching are compared with time-domain \ac{LMS} results.}
    \label{fig:statistical_pdl}
\end{figure*}

Finally, we draw the \ac{PDL} magnitude of each element independently from a Maxwell distribution with per-device standard deviation $\sigma_{\mathrm{PDL}}=0.14$ dB. This moderate spread is motivated by the statistical descriptions and characterizations of device \ac{PDL}~\cite{DAmico2022Statistical,Borraccini2023WSSPDL}. Because the device magnitudes themselves are random, \autoref{fig:statistical_pdl} compares only the two moment-matching models with time-domain \ac{LMS} since no exact \ac{PDF} solution has been derived in this work. The scalar model again places too much probability at higher \ac{SNR} and does not reproduce the simulated density as closely as \ac{MIMO} \ac{ZFE}. Thus, even with modest statistical per-device \ac{PDL}, accounting for polarization mixing matters for accurate lower tail margins.

\subsection{Quantitative Model Comparison}

\begin{table*}[ht]
\centering
\caption{Agreement of the analytical \ac{SNR} distributions with the time-domain
\ac{LMS} results. Signed errors are model minus simulation; positive $\Delta\overline{\rho}$
or $\Delta Q_p$ indicates an optimistic \ac{SNR} prediction. The three quantile
columns refer to the lower tail of the \ac{SNR} distribution. The X and Y
polarizations are pooled within each test.}
\label{tab:pdl_model_validation}
\footnotesize
\setlength{\tabcolsep}{3.3pt}
\begin{tabular}{|l|l|rr|rr|rrr|}
\hline
PDL test & Model & \multicolumn{2}{|c|}{Location and width (dB)} &
  \multicolumn{2}{c|}{Distribution fit} &
  \multicolumn{3}{c|}{Left-tail error $\Delta Q_\epsilon$ (dB)} \\
\cline{3-4}\cline{5-6}\cline{7-9}
 & & $\Delta\overline{\rho}$ & $\Delta\sigma_{\rho}$ &
$\mathrm{RMSE}_{\rm mass}$ & $D_{\rm KS}$ & $\epsilon=1\%$ & $\epsilon=5\%$ & $\epsilon=10\%$ \\
\hline
$8\times0.2$ dB & Scalar ZFE (exact) & $+0.013$ & $-0.001$ & 0.00313 & 0.0377 & $+0.009$ & $+0.013$ & $+0.011$ \\
 & MIMO ZFE (exact) & $+0.002$ & $-0.001$ & 0.00144 & 0.0113 & $-0.002$ & $+0.004$ & $+0.001$ \\
 & MIMO ZFE (moment-matching) & $+0.002$ & $-0.001$ & 0.00180 & 0.0148 & $-0.007$ & $+0.005$ & $+0.002$ \\
 & MIMO MMSEE (exact) & $+0.002$ & $-0.001$ & 0.00145 & 0.0115 & $-0.002$ & $+0.004$ & $+0.001$ \\
\hline
$8\times3$ dB & Scalar ZFE (exact) & $+2.558$ & $-0.081$ & 0.01514 & 0.4327 & $+2.422$ & $+2.586$ & $+2.603$ \\
 & MIMO ZFE (exact) & $+0.016$ & $-0.032$ & 0.00103 & 0.0065 & $+0.086$ & $+0.083$ & $+0.039$ \\
 & MIMO ZFE (moment-matching) & $+0.035$ & $+0.036$ & 0.00135 & 0.0125 & $+0.131$ & $+0.130$ & $+0.066$ \\
 & MIMO MMSEE (exact) & $+0.049$ & $-0.032$ & 0.00106 & 0.0107 & $+0.127$ & $+0.119$ & $+0.075$ \\
\hline
Nonuniform PDL & Scalar ZFE (exact) & $+0.630$ & $-0.020$ & 0.01883 & 0.2303 & $+0.447$ & $+0.535$ & $+0.591$ \\
 & MIMO ZFE (exact) & $+0.055$ & $-0.016$ & 0.00204 & 0.0225 & $+0.094$ & $+0.058$ & $+0.058$ \\
 & MIMO ZFE (moment-matching) & $+0.057$ & $0.000$ & 0.00405 & 0.0330 & $+0.022$ & $+0.089$ & $+0.112$ \\
 & MIMO MMSEE (exact) & $+0.060$ & $-0.016$ & 0.00215 & 0.0243 & $+0.096$ & $+0.062$ & $+0.062$ \\
\hline
Maxwell PDL & Scalar ZFE (moment-matching) & $+0.039$ & $+0.002$ & 0.00299 & 0.0607 & $+0.033$ & $+0.034$ & $+0.033$ \\
($\sigma_{\rm PDL}=0.14$ dB) & MIMO ZFE (moment-matching) & $+0.002$ & $+0.003$ & 0.00128 & 0.0071 & $-0.004$ & $-0.004$ & $-0.003$ \\
\hline
\end{tabular}
\end{table*}

\autoref{tab:pdl_model_validation} quantifies the agreement between the analytical distributions and time-domain \ac{LMS} results. As in \eqref{eq:snr_dB}, let $\rho$ denote the post-equalization \ac{SNR} expressed in dB, $F_m(\rho)$ the \ac{CDF} predicted by model $m$, and $\widehat{F}_{\mathrm{LMS}}(\rho)$ the empirical \ac{CDF} obtained by pooling the X and Y polarization observations. We use $\rho$ here to distinguish the scalar \ac{SNR} variable from the transmitted signal vector $\mathbf s$ in Section~\ref{sec:modeling}. The signed errors in the mean and standard deviation measure the location and width of each modeled distribution:
\begin{equation}
\Delta\overline{\rho}_m=\mathbb{E}_m[\rho]-\overline{\rho}_{\mathrm{LMS}},\qquad
\Delta\sigma_{\rho,m}=\sigma_{\rho,m}-\widehat{\sigma}_{\rho,\mathrm{LMS}}.
\label{eq:pdl_location_width_errors}
\end{equation}
Here, the overbar denotes the sample mean and $\widehat{\sigma}_{\rho,\mathrm{LMS}}$ is the sample standard deviation. For the overall fit, divide the \ac{SNR} axis into $B$ bins with edges $e_b$. Let $\widehat{p}_b$ denote the simulated fraction in bin $b$, and let $p_{m,b}=F_m(e_{b+1})-F_m(e_b)$ denote its modeled probability. The probability-mass error is
\begin{equation}
\mathrm{RMSE}_{\mathrm{mass},m}=
\left[\frac{1}{B}\sum_{b=1}^{B}
\left(p_{m,b}-\widehat{p}_b\right)^2\right]^{1/2}.
\label{eq:pdl_mass_rmse}
\end{equation}
The maximum distance between the predicted and empirical \acp{CDF} is
\begin{equation}
D_{\mathrm{KS},m}=\sup_{\rho}
\left|F_m(\rho)-\widehat{F}_{\mathrm{LMS}}(\rho)\right|.
\label{eq:pdl_ks_distance}
\end{equation}
The mass \ac{RMSE} depends on the binning and is therefore compared between models within each test. As in~\cite{Miotto2026Disaggregable}, the signed error in a lower tail quantile is
\begin{equation}
\Delta Q_{m,\epsilon}=F_m^{-1}(\epsilon)-\widehat{F}_{\mathrm{LMS}}^{-1}(\epsilon).
\label{eq:pdl_quantile_error}
\end{equation}
We choose $\epsilon \in\{1\%,5\%,10\%\}$ to obtain tail estimates supported by approximately 6000 independent link realizations per test; the two observations from each realization are pooled but share the same link. More extreme outage levels cannot be resolved reliably with this sample size. Positive $\Delta\overline{\rho}_m$ and $\Delta Q_{m,\epsilon}$ mean that the model predicts an optimistic \ac{SNR} or margin.

The table confirms that the difference between scalar and \ac{MIMO} models grows as the \ac{PDL} configuration becomes more demanding. At 0.2 dB per element, the predictions are already close, although exact \ac{MIMO} \ac{ZFE} lowers $D_{\mathrm{KS}}$ from 0.0377 to 0.0113. In the 3 dB stress test, the scalar \ac{ZFE} overestimates the mean by 2.558 dB and the 1\% quantile by 2.422 dB, compared with 0.016 and 0.086 dB for exact \ac{MIMO} \ac{ZFE}. For nonuniform \ac{PDL}, its mean error falls from 0.630 to 0.055 dB, and $D_{\mathrm{KS}}$ from 0.2303 to 0.0225. With Maxwell-distributed magnitudes, \ac{MIMO} \ac{ZFE} moment-matching lowers $D_{\mathrm{KS}}$ from 0.0607 for the scalar model to 0.0071 and reduces the absolute 1\% quantile error from 0.033 to 0.004 dB. In the three characterized-\ac{PDL} cases, the exact \ac{MIMO} laws give the smallest overall distribution errors, although moment-matching can be closer at an individual quantile.

The exact \ac{MIMO} \ac{ZFE} and \ac{MMSEE} densities are very similar in these tests; their predicted means differ by at most 0.033 dB. Negligible bandwidth limitation removes the filtering effects examined in~\cite{Miotto2026Generalized}, which helps explain this agreement for the present scenarios. It does not imply that the two equalizers are generally equivalent. Equations~\eqref{eq:snr_ZFE} and~\eqref{eq:gammaMM} show that, for a fixed channel realization, $\mathrm{SNR}_{p,\mathrm{MMSEE}}\geq\mathrm{SNR}_{p,\mathrm{ZFE}}$, with equality only when $C_{xy}=0$. The inequality also holds after conversion to dB. Hence, even without filtering, off-diagonal noise covariance caused by polarization mixing can make \ac{MIMO} \ac{ZFE} conservative relative to the ideal \ac{MMSEE}; the small observed gap must be understood in the context of the links studied here.

\section{CONCLUSIONS}

We derived \ac{MIMO} \ac{ZFE} and \ac{MMSEE} models for the \ac{PDL}-induced distribution of post-equalization \ac{SNR} and validated them against time-domain simulations with adaptive \ac{LMS} equalization. For weak \ac{PDL}, scalar \ac{ZFE} gives similar predictions; with stronger or nonuniform device \ac{PDL}, polarization mixing makes its \ac{SNR} and lower tail margin predictions optimistic. The difference persists when moderate per-device \ac{PDL} magnitudes are drawn from a statistical distribution. In the scenarios examined, where bandwidth limitations are negligible, the \ac{MIMO} \ac{ZFE} closely follows both the simulated results and the ideal \ac{MIMO} \ac{MMSEE}. Its transparent receiver model is therefore a useful basis for including the \ac{PDL} penalty in the transmission model of an \ac{ONDT}. The \ac{MIMO} \ac{MMSEE} formulation remains essential for future studies of the interplay between \ac{PDL}, optical filtering, and \ac{NLI}. With characterized per-device \ac{PDL}, the exact \ac{MIMO} laws provide the most accurate overall distribution predictions, but direct evaluation of their nested integrals is computationally costly; exploiting their structure to accelerate evaluation is a subject for future work. Moment-matching models provide an efficient, disaggregable alternative for \ac{ONDT} applications. When only the per-device \ac{PDL} distribution is known, \ac{MIMO} \ac{ZFE} moment-matching is the most accurate of the statistical-device models assessed here.

\appendices
\section{Jones Matrices, Power Normalization, and Pauli Identities}
\label{app:jones}
\subsection{Field transfer and Power Matrices}
A Jones matrix maps a complex optical field $\mathbf e$ to $\mathbf J\mathbf e$. Its input-basis power matrix is
\begin{equation}
 \mathbf P_{\rm in}=\mathbf J^\dagger\mathbf J,\qquad
 \|\mathbf J\mathbf e\|^2=\mathbf e^\dagger\mathbf P_{\rm in}\mathbf e.\label{eq:powerin}
\end{equation}
For isotropic input noise with covariance $q\I$, the output covariance is instead $q\mathbf P_{\rm out}$, where $\mathbf P_{\rm out}=\mathbf J\mathbf J^\dagger$. The two power matrices have the same eigenvalues and trace, but generally different eigenvectors. In the polar decomposition $\mathbf J=\mathbf U\mathbf P_{\rm in}^{1/2}$,
\begin{equation}
 \mathbf P_{\rm out}=\mathbf U\mathbf P_{\rm in}\mathbf U^\dagger.\label{eq:polar}
\end{equation}
For the chosen positive Hermitian representative $\mathbf J=\mathbf P_{\rm in}^{1/2}$, the two matrices coincide. Independent isotropic hinge orientations allow the statistical representation used here~\cite{Zarkosvky2020Statistical}; the local isotropic noises are unchanged by the absorbed rotations. This is not a matrix identity for an arbitrary physical Jones matrix. Moreover, a cascade of differently oriented Hermitian matrices need not be Hermitian.

\subsection{Trace-two and determinant-one conventions}
If the principal power transmissions are $p_+\ge p_->0$, we remove their common mean $g=(p_++p_-)/2$ and define:
\begin{equation}
 \gamma=\frac{p_+-p_-}{p_++p_-},\quad
 \mathbf P=\frac{\mathbf P_{\rm in}^{\rm phys}}g
 =\I+\gamma\widehat{\mathbf a}\cdot\bm\sigma.\label{eq:normalization}
\end{equation}
Then $\tr\mathbf P=2$, $\det\mathbf P=1-\gamma^2$, and the power eigenvalues are $1\pm\gamma$. The associated positive Jones matrix has field eigenvalues $\sqrt{1\pm\gamma}$ and
\begin{equation}
 \tr(\mathbf J^\dagger\mathbf J)=2,\qquad
 \tr\mathbf J=\sqrt{1+\gamma}+\sqrt{1-\gamma}.\label{eq:Jonestrace}
\end{equation}
Hence, trace normalization is imposed on the power matrix, or equivalently on the squared Frobenius norm of $\mathbf J$; it does not impose $\tr\mathbf J=2$.

The determinant-one convention of~\cite{Zarkosvky2020Statistical} instead uses
\begin{equation}
 \mathbf P_{\det=1}=\frac{\mathbf P}{\sqrt{1-\gamma^2}},\qquad
 \mathbf J_{\det=1}=\frac{\mathbf J}{(1-\gamma^2)^{1/4}}.\label{eq:detnorm}
\end{equation}
Both conventions represent the same differential loss, but their common gains differ. In a distributed-noise calculation, that difference must also be applied to the noise budget. If $\mathbf J_i^{\rm phys}=\sqrt{g_i}\mathbf J_i$, the input-referred coefficient is $q_i=q_i^{\rm phys}/\prod_{k=1}^ig_k$. This prevents double-counting of common attenuation or amplifier gain. A trace-two hinge is a normalized differential-loss element, not a passive unit-insertion-loss device.

\subsection{Short recall of Pauli Algebra}
We use
\begin{equation}
 \sigma_1=\begin{pmatrix}0&1\\1&0\end{pmatrix},\quad
 \sigma_2=\begin{pmatrix}0&-\mathrm i\\\mathrm i&0\end{pmatrix},\quad
 \sigma_3=\begin{pmatrix}1&0\\0&-1\end{pmatrix}.
\end{equation}
They satisfy $\tr\sigma_a=0$, $\tr(\sigma_a\sigma_b)=2\delta_{ab}$, and
\begin{equation}
 (\mathbf a\cdot\bm\sigma)(\mathbf b\cdot\bm\sigma)
 =(\mathbf a\cdot\mathbf b)\I+
 \mathrm i(\mathbf a\times\mathbf b)\cdot\bm\sigma.\label{eq:pauli}
\end{equation}
For a Hermitian matrix $\mathbf A=a_0\I+\mathbf a\cdot\bm\sigma$,
\begin{align}
 \tr\mathbf A&=2a_0,&\det\mathbf A&=a_0^2-\|\mathbf a\|^2,\nonumber\\
 \mathbf A^{-1}&=\frac{a_0\I-\mathbf a\cdot\bm\sigma}{a_0^2-\|\mathbf a\|^2}.&&\label{eq:paulidet}
\end{align}
In particular,
\begin{equation}
 \mathbf P_i^{-1}=\frac{\I-\gamma_i\widehat{\mathbf a}_i\cdot\bm\sigma}{1-\gamma_i^2}.\label{eq:Pinverse}
\end{equation}
For any nonzero Jones vector $\mathbf v$, its normalized Stokes vector has components $s_a(\mathbf v)=\mathbf v^\dagger\sigma_a\mathbf v/\|\mathbf v\|^2$ and unit length. This identifies $\mu_{p,i}=\widehat{\mathbf a}_i\cdot\mathbf s(\mathbf v_{p,i-1})$ in~\eqref{eq:factor}. Likewise, writing $\C_i=t_i\I+\mathbf c_i\cdot\bm\sigma$ gives $\|\mathbf c_i\|=\sqrt{t_i^2-d_i}$ and $\eta_i=\widehat{\mathbf a}_i\cdot\mathbf c_i/\|\mathbf c_i\|$ in~\eqref{eq:tupdate}. If $\mathbf c_i=0$, the angle is immaterial. Finally,\ $\det(\mathbf A+q\I)=\det\mathbf A+q\tr\mathbf A+q^2$ supplies the isotropic-noise update~\eqref{eq:dupdate}.

\section{MIMO MMSEE Derivations}
\label{app:mimo_mmsee}

\subsection{Derivation of the MMSEE Error Covariance}
\label{app:mmsee_error_covariance}

From \eqref{eq:received} and \eqref{eq:Wmmse}, the received vector is $\mathbf y=\mathbf H\mathbf s+
\mathbf n$ and the \ac{MMSEE} estimate is
$\hat{\mathbf s}_{\mathrm{MMSEE}}=P_s(\mathbf C+P_s\mathbf I)^{-1}
\mathbf H^{-1}\mathbf y$. Substitution gives the error directly:
\begin{equation}
\begin{aligned}
\mathbf s-\hat{\mathbf s}
={}&\mathbf s
 -P_s(\mathbf C+P_s\mathbf I)^{-1}\mathbf s\\
&-P_s(\mathbf C+P_s\mathbf I)^{-1}
  \mathbf H^{-1}\mathbf n\\
={}&\mathbf C(\mathbf C+P_s\mathbf I)^{-1}\mathbf s\\
&-P_s(\mathbf C+P_s\mathbf I)^{-1}
  \mathbf H^{-1}\mathbf n.
\end{aligned}
\label{eq:app_mmsee_error}
\end{equation}
The last equality uses
$\mathbf I-P_s(\mathbf C+P_s\mathbf I)^{-1}
=\mathbf C(\mathbf C+P_s\mathbf I)^{-1}$.
Since $\mathbf C=\mathbf C^\dagger$, the inverse
$(\mathbf C+P_s\mathbf I)^{-1}$ is also Hermitian. Taking the
conjugate transpose of \eqref{eq:app_mmsee_error} yields
\begin{equation}
\begin{aligned}
(\mathbf s-\hat{\mathbf s}_{\mathrm{MMSEE}})^\dagger
={}&\mathbf s^\dagger
  (\mathbf C+P_s\mathbf I)^{-1}\mathbf C\\
&-P_s\mathbf n^\dagger\mathbf H^{-\dagger}
  (\mathbf C+P_s\mathbf I)^{-1}.
\end{aligned}
\label{eq:app_mmsee_error_dagger}
\end{equation}
Multiplication of \eqref{eq:app_mmsee_error} and
\eqref{eq:app_mmsee_error_dagger} produces all four terms:
\begin{equation}
\begin{aligned}
&(\mathbf s-\hat{\mathbf s}_{\mathrm{MMSEE}})
 (\mathbf s-\hat{\mathbf s}_{\mathrm{MMSEE}})^\dagger\\
&=\mathbf C(\mathbf C+P_s\mathbf I)^{-1}
   \mathbf s\mathbf s^\dagger\\
&\quad\cdot(\mathbf C+P_s\mathbf I)^{-1}\mathbf C\\
&\quad-P_s\mathbf C(\mathbf C+P_s\mathbf I)^{-1}
   \mathbf s\mathbf n^\dagger\\
&\qquad\cdot\mathbf H^{-\dagger}
   (\mathbf C+P_s\mathbf I)^{-1}\\
&\quad-P_s(\mathbf C+P_s\mathbf I)^{-1}
   \mathbf H^{-1}\mathbf n\mathbf s^\dagger\\
&\qquad\cdot(\mathbf C+P_s\mathbf I)^{-1}
   \mathbf C\\
&\quad+P_s^2(\mathbf C+P_s\mathbf I)^{-1}
   \mathbf H^{-1}\mathbf n\mathbf n^\dagger\\
&\qquad\cdot\mathbf H^{-\dagger}
   (\mathbf C+P_s\mathbf I)^{-1}.
\end{aligned}
\label{eq:app_mmsee_error_product}
\end{equation}
The centered dots in \eqref{eq:app_mmsee_error_product} only
continue a matrix product onto the next line. Taking expectations,
the two mixed terms vanish because
$\mathbb E[\mathbf s\mathbf n^\dagger]
=\mathbb E[\mathbf n\mathbf s^\dagger]=\mathbf 0$.
Moreover, $\mathbb E[\mathbf s\mathbf s^\dagger]=P_s\mathbf I$
and $\mathbb E[\mathbf n\mathbf n^\dagger]=\mathbf R_n$, with
$\mathbf H^{-1}\mathbf R_n\mathbf H^{-\dagger}=\mathbf C$.
Therefore,
\begin{equation}
\begin{aligned}
&\mathbb E\!\left[(\mathbf s-\hat{\mathbf s}_{\mathrm{MMSEE}})
   (\mathbf s-\hat{\mathbf s}_{\mathrm{MMSEE}})^\dagger\right]\\
&=P_s\mathbf C(\mathbf C+P_s\mathbf I)^{-2}
  \mathbf C\\
&\quad+P_s^2(\mathbf C+P_s\mathbf I)^{-1}
  \mathbf C(\mathbf C+P_s\mathbf I)^{-1}.
\end{aligned}
\label{eq:app_mmsee_expected_error}
\end{equation}
Finally, $\mathbf C$ commutes with
$(\mathbf C+P_s\mathbf I)^{-1}$ because the latter is the inverse
of $\mathbf C$ plus a scalar multiple of the identity. Dividing
\eqref{eq:app_mmsee_expected_error} by $P_s$ and factoring gives
\begin{equation}
\begin{aligned}
\mathbf M
&=\mathbf C^2(\mathbf C+P_s\mathbf I)^{-2}
 +P_s\mathbf C(\mathbf C+P_s\mathbf I)^{-2}\\
&=\mathbf C(\mathbf C+P_s\mathbf I)
  (\mathbf C+P_s\mathbf I)^{-2}\\
&=\mathbf C(\mathbf C+P_s\mathbf I)^{-1}.
\end{aligned}
\label{eq:app_mmsee_covariance_result}
\end{equation}

\subsection{Power of Signal, Noise and Cross-Polarization Interference}
\label{app:mmsee_output_powers}

The \ac{MMSEE} output can be decomposed into its signal and noise
contributions as
$\hat{\mathbf s}_{\mathrm{MMSEE}}=(\mathbf I-\mathbf M)\mathbf s+
\mathbf W_{\mathrm{MMSEE}}\cdot \mathbf n$; here
$\mathbf W_{\mathrm{MMSEE}}\mathbf H=\mathbf I-\mathbf M$ follows
from \eqref{eq:Wmmse} and \eqref{eq:app_mmsee_covariance_result}.
For the tributary $p$ and the other tributary $\bar p$, this reads
\begin{equation}
\begin{aligned}
\hat s_{p,\mathrm{MMSEE}}={}&(1-M_{pp})s_p-M_{p\bar p}s_{\bar p}\\
&+[\mathbf W_{\mathrm{MMSEE}}\cdot \mathbf n]_p.
\end{aligned}
\label{eq:app_mmsee_output_p}
\end{equation}
Since $\mathbb E[|s_p|^2]=P_s$ and $\mathbf M$ is Hermitian,
$M_{pp}$ is real. The power of the desired component of
\eqref{eq:app_mmsee_output_p} is therefore
\begin{equation}
\mathbb E\!\left[|(1-M_{pp})s_p|^2\right]
=P_s(1-M_{pp})^2.
\label{eq:app_mmsee_desired_power}
\end{equation}
The term containing $s_{\bar p}$ is residual cross-polarization
interference. Its power is
\begin{equation}
\mathbb E\!\left[|M_{p\bar p}s_{\bar p}|^2\right]
=P_s|M_{p\bar p}|^2.
\label{eq:app_mmsee_crosspol_power}
\end{equation}
The additive-noise contribution is obtained by applying the
same receiver to $\mathbf n$. Using
$\mathbf H^{-1}\mathbf R_n\mathbf H^{-\dagger}=\mathbf C$,
\begin{equation}
\begin{aligned}
&\mathbb E\!\left[(\mathbf W_{\mathrm{MMSEE}}\cdot \mathbf n)
 (\mathbf W_{\mathrm{MMSEE}}\cdot \mathbf n)^\dagger\right]\\
&=P_s^2(\mathbf C+P_s\mathbf I)^{-1}
  \mathbf C(\mathbf C+P_s\mathbf I)^{-1}\\
&=P_s\mathbf M(\mathbf I-\mathbf M).
\end{aligned}
\label{eq:app_mmsee_filtered_noise_cov}
\end{equation}
Here $\mathbf C$ commutes with $(\mathbf C+P_s\mathbf I)^{-1}$,
and $\mathbf I-\mathbf M=P_s(\mathbf C+P_s\mathbf I)^{-1}$.
For a $2\times2$ Hermitian $\mathbf M$,
$(\mathbf M^2)_{pp}=M_{pp}^2+|M_{p\bar p}|^2$.
Consequently, the additive-noise power on tributary $p$ is
\begin{equation}
\begin{aligned}
&\mathbb E\!\left[|[\mathbf W_{\mathrm{MMSEE}}\cdot \mathbf n]_p|^2\right]\\
&=P_s\left[M_{pp}(1-M_{pp})
  -|M_{p\bar p}|^2\right].
\end{aligned}
\label{eq:app_mmsee_noise_power}
\end{equation}
The transmitted tributaries are uncorrelated, and the noise
is independent of both. Adding \eqref{eq:app_mmsee_crosspol_power}
and \eqref{eq:app_mmsee_noise_power}, the power of all undesired
components at output $p$ is $P_sM_{pp}(1-M_{pp})$.
Thus \eqref{eq:app_mmsee_desired_power} gives
\begin{equation}
\begin{aligned}
\mathrm{SNR}_{p,\mathrm{MMSEE}}
&=\frac{P_s(1-M_{pp})^2}
        {P_sM_{pp}(1-M_{pp})}\\
&=\frac{1}{M_{pp}}-1.
\end{aligned}
\label{eq:app_mmsee_sinr_from_powers}
\end{equation}
The cancellation of $|M_{p\bar p}|^2$ in the sum does not
eliminate the influence of off-diagonal noise covariance:
$M_{pp}$ itself depends on $C_{p\bar p}$. In fact, direct
inversion of the $2\times2$ matrix $P_s\mathbf I+\mathbf C$
gives
\begin{equation}
\begin{aligned}
M_{pp}
&=\frac{C_{pp}(P_s+C_{\bar p\bar p})
         -|C_{p\bar p}|^2}
        {\det(P_s\mathbf I+\mathbf C)},\\
1-M_{pp}
&=\frac{P_s(P_s+C_{\bar p\bar p})}
        {\det(P_s\mathbf I+\mathbf C)}.
\end{aligned}
\label{eq:app_mmsee_mpp_explicit}
\end{equation}
Substituting in \eqref{eq:app_mmsee_sinr_from_powers} recovers
the expression used in \eqref{eq:gammaMM}:
\begin{equation}
\mathrm{SNR}_{p,\mathrm{MMSEE}}
=\frac{P_s}
{C_{pp}-|C_{p\bar p}|^2/(P_s+C_{\bar p\bar p})}.
\label{eq:app_mmsee_sinr_covariance}
\end{equation}

\section*{ACKNOWLEDGMENT}
Part of this work was carried out during E. Miotto’s research internship at NTT Network Innovation Laboratories, Yokosuka, Kanagawa, Japan, within the Vulcanus in Japan 2026-2027 programme, managed by the EU–Japan Centre for Industrial Cooperation and co-funded by the European Union. E. Miotto gratefully acknowledges NTT and the EU-Japan Centre for their support.

\bibliographystyle{IEEEtran}
\bibliography{references}

\begin{IEEEbiography}[{\includegraphics[width=1in,height=1.25in,clip,keepaspectratio]{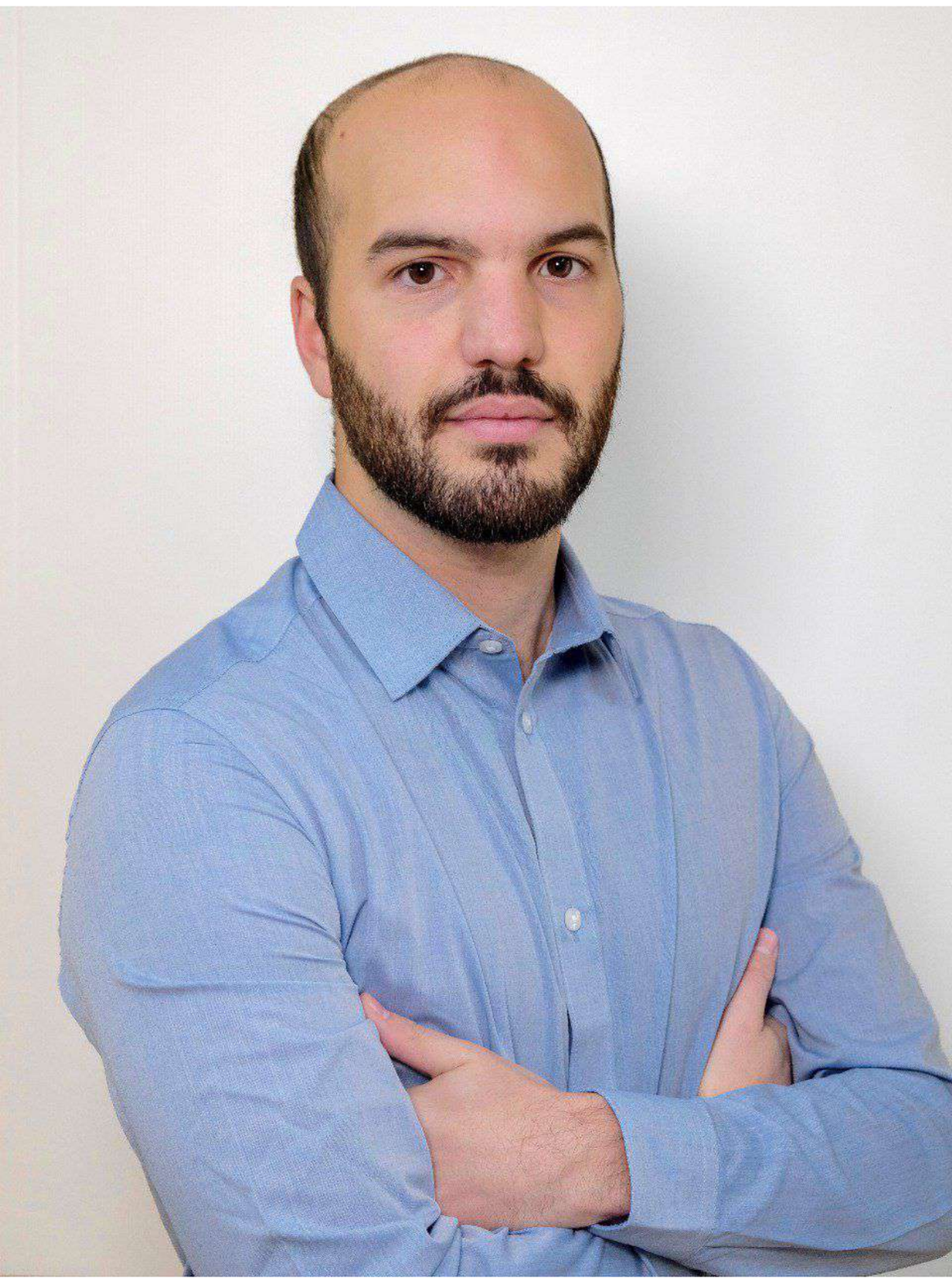}}]{ENRICO MIOTTO } (Graduate Student Member, IEEE)
is a Ph.D. student with the Open PLANET Lab research group at the Department of Electronics and Telecommunications of Politecnico di Torino, Italy. He received his B.Sc. degree summa cum laude in Information Engineering from Università degli Studi di Padova in 2022. He moved to Politecnico di Torino to pursue an M.Sc. degree in Communications Engineering, specializing in optical-fiber communications, and graduated summa cum laude in 2024. In 2026 he worked as a research intern at the NTT Network Innovation Laboratories in Yokosuka, Kanagawa, Japan.
His research interests encompass optical networking, with a focus on mathematical and physical statistical modeling applied to optical communications. His recent publications address system-margin assessment of filtering penalties and polarization-dependent loss due to wavelength-selective switches, specifically with regard to quality-of-transmission estimation for the development of an optical network digital twin.
\end{IEEEbiography}

\begin{IEEEbiography}[{\includegraphics[width=1in,height=1.25in,clip,keepaspectratio]{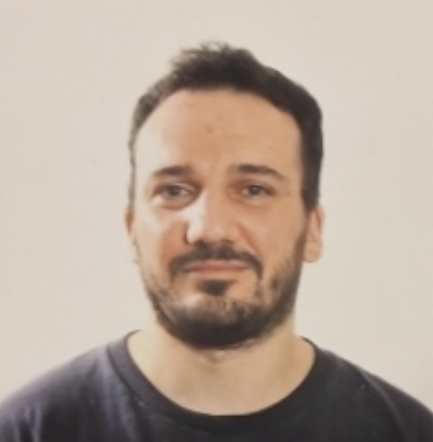}}]{ANDREA D'AMICO } (Member, IEEE) is a researcher at NEC Laboratories America, Princeton, USA. He received the B.S. and M.S. degrees in Physics from Università di Pisa in 2012 and 2016, and he obtained his Ph.D. in Electric, Electronic and Communication Engineering from Politecnico di Torino in 2023. He worked as a software engineer at NTT Data in Milan on big-data projects in 2018. He joined NEC Laboratories America in 2023 to conduct research on optical communications and networking, focusing on optical transmission and optical network digital twins. He is currently the co-leader of the PSE group in the Telecom Infra Project and co-maintainer of the open-source library GNPy.
\end{IEEEbiography}

\begin{IEEEbiography}
[{\includegraphics[width=1in,height=1.25in,clip,keepaspectratio]{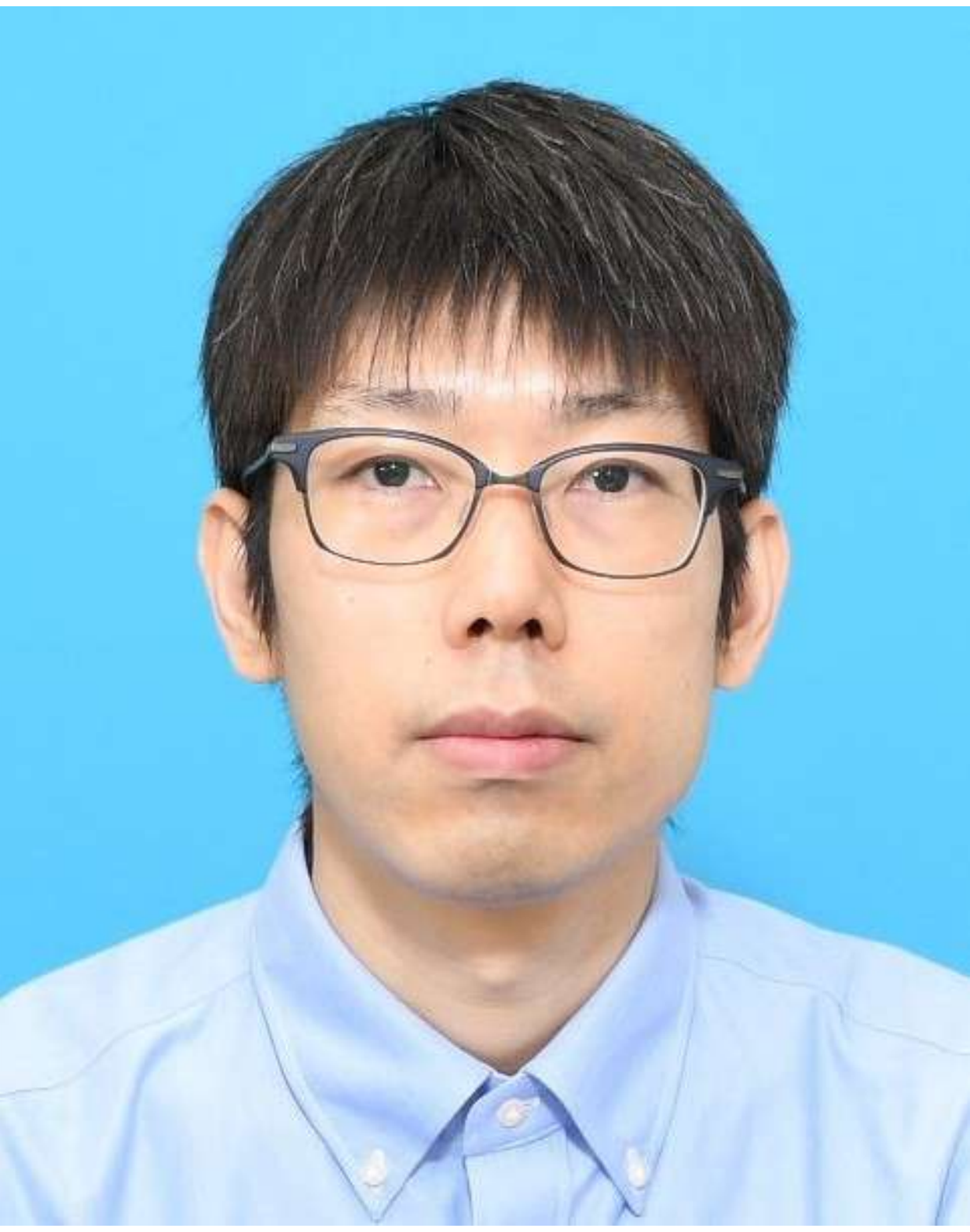}}]{TORU MANO } 
is a Senior Research Engineer at Network Innovation Laboratories, NTT, Inc., Japan.
He received his B.E. degree and his master's degree in information science and technology from the University of Tokyo in 2009 and 2011, respectively.
He joined NTT Laboratories in 2011.
He received his Ph.D. degree in computer science and information technology from Hokkaido University in 2020.
His research interests include optical networking, network optimization, and network softwarization.   
\end{IEEEbiography}

\begin{IEEEbiography}[{\includegraphics[width=1in,height=1.25in,clip,keepaspectratio]{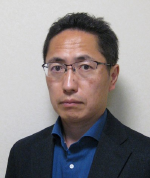}}]{HIDEKI NISHIZAWA } (Senior Member, IEEE) is a Senior Research Engineer at NTT Network Innovation Laboratories, NTT Corporation, Japan. He received the B.S. and M.S. degrees in Physics from Chiba University, Japan, in 1994 and 1996, respectively. He joined NTT Laboratories in 1996, where he has been engaged in research and development of open and disaggregated optical networking technologies and Optical Network Digital Twins (ONDTs). He also serves as the Coordinator of the Open APN Task Force in the Innovative Optical and Wireless Network (IOWN) Global Forum and Co-Leader of the Disaggregated Optical Systems (DOS) Subgroup in the Telecom Infra Project (TIP) Open Optical and Packet Transport (OOPT) Project Group. He received the Ph.D. degree in Information Science and Technology from Hokkaido University, Japan, in 2025. He is a Senior Member of the IEEE. His current research interests include open optical networking, Optical Network Digital Twins, AI-assisted optical network operations, and multi-vendor interoperability.
\end{IEEEbiography}

\begin{IEEEbiography}[{\includegraphics[width=1in,height=1.25in,clip,keepaspectratio]{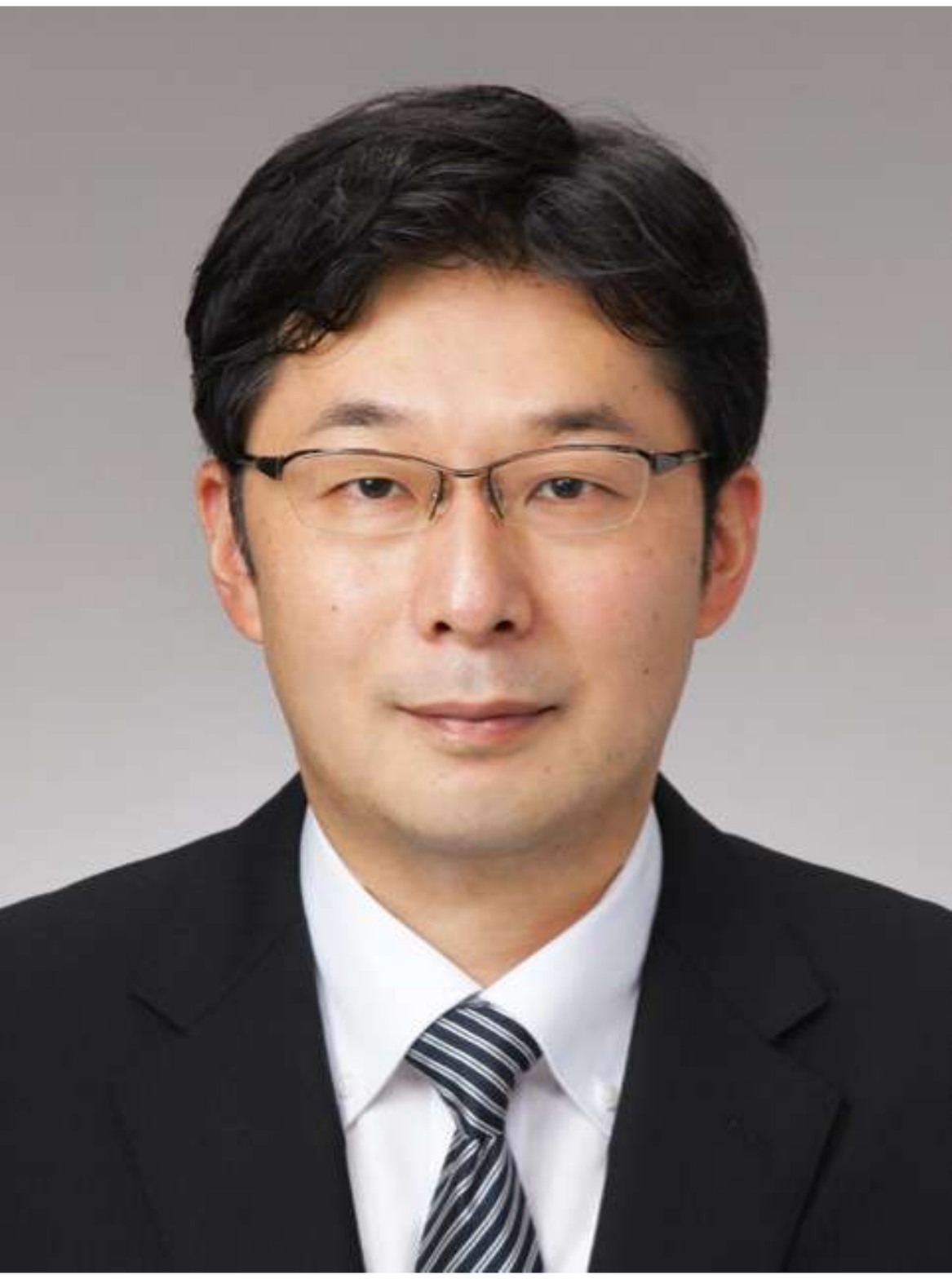}}]{YOSHIAKI SONE } (Senior Member, IEEE) is a Group Leader with the Omni Transport Networking Research Group, Frontier Communication Laboratory, NTT Network Innovation Laboratories, Japan. He received his M.E. degree in communications engineering from Tohoku University, Japan. Since joining NTT in 2003, he has led research and technology development in optical and packet networking, including pioneering work on elastic optical networking (SLICE), commercialization of carrier-grade Ethernet services, field application engineering for coherent DSP technologies in the U.S., and open optical transport network architectures. His current research interests include optical network digital twin technologies, autonomous optical network control, and optical interconnect networks for AI clusters.
He has contributed extensively to international standardization and industry activities, including IEEE 802.3, OIF, the IOWN Global Forum, and OpenROADM MSA. He served as Deputy Chair of OpenROADM MSA from 2022 to 2023 and currently serves as its Chair. He received the TTC President’s Award in Japan in 2025.
\end{IEEEbiography}

\begin{IEEEbiography}[{\includegraphics[width=1in,height=1.25in,clip,keepaspectratio]{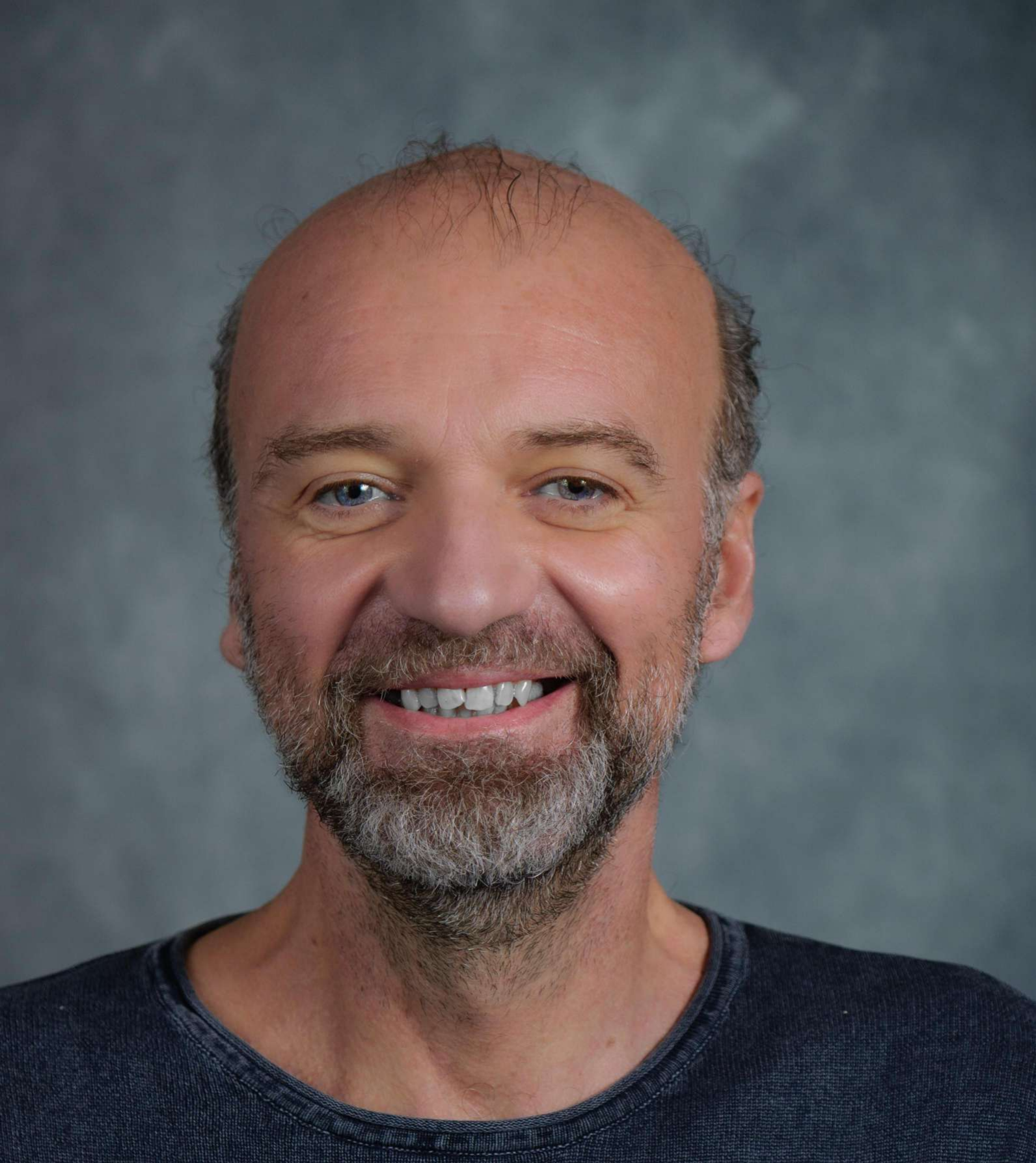}}]{VITTORIO CURRI } (Fellow, IEEE)
received the Laurea degree in electrical engineering cum laude in 1995, and the Scientific Doctoral degree in optical communications in 1999, both from Politecnico di Torino (PoliTO), Italy. He is a founding member of the OptCom group and PhotonLab at PoliTO and currently leads the Open PLANET Lab. He is a Full Professor in the Department of Electronics and Telecommunications at PoliTO. He has been a visiting scholar at Stanford University and the University of California, Santa Barbara. His major research interests are in fiber transmission modeling, including nonlinearities, transmitter and receiver optimization, design strategies for optical links, Raman amplification, and the simulation and modeling of optical communication systems. Prof. Curri was among the early promoters of multiband transmission in single-mode fibers and is also active in analyzing the impact of the physical layer on the planning and control of open and disaggregated optical networks based on vendor-neutral digital twins, including AI techniques. He is the Scientific Chair of the GNPy open-source project within the industry consortium Telecom Infra Project. He was also an early promoter of using the optical network as a sensor. Prof. Curri is an IEEE Fellow, an Optica Fellow, and an AAIA Fellow, and is the co-author of more than 600 scientific publications.
\end{IEEEbiography}

\end{document}